\documentclass[submission]{eptcs}

\usepackage[T1]{fontenc}
\usepackage[utf8]{inputenc}
\usepackage{microtype}
\usepackage{amsmath,amssymb,amsthm,mathtools}
\usepackage{booktabs,tabularx,array,longtable,multirow}
\usepackage{enumitem}
\usepackage{xcolor}
\usepackage{graphicx}
\usepackage{tikz}
\usepackage{quantikz}
\usepackage{placeins}
\usetikzlibrary{arrows.meta,positioning,calc,fit,cd}
\usepackage{listings}
\usepackage{hyperref}
\usepackage[nameinlink,noabbrev]{cleveref}
\usepackage{cite}

\hypersetup{
  colorlinks=true,
  linkcolor=blue!45!black,
  citecolor=blue!45!black,
  urlcolor=blue!45!black
}
\setlist{nosep}
\newtheorem{theorem}{Theorem}[section]
\newtheorem{proposition}[theorem]{Proposition}
\newtheorem{lemma}[theorem]{Lemma}

\newtheorem{definition}[theorem]{Definition}
\newtheorem{remark}[theorem]{Remark}

\newcommand{\Fsp}{\mathcal F^{\times}_{\mathrm{sp}}}

\newcommand{\Ncl}{\operatorname{Ncl}}

\newcommand{\Ftwo}{\mathbb F_2}
\newcommand{\Aut}{\operatorname{Aut}}
\newcommand{\im}{\operatorname{im}}
\newcommand{\id}{\mathrm{id}}

\definecolor{eqBlue}{HTML}{246B91}
\definecolor{eqGreen}{HTML}{21786B}
\definecolor{eqAmber}{HTML}{B87918}
\newcommand{\GeoRule}[3]{\expandafter\def\csname colour#1\endcsname{#2}\expandafter\def\csname record#1\endcsname{#3}}
\GeoRule{R3}{eqBlue}{100}\GeoRule{R2}{eqGreen}{010}\GeoRule{R4}{eqAmber}{001}
\GeoRule{C2}{eqBlue}{100}\GeoRule{C3}{eqGreen}{010}\GeoRule{C4}{eqAmber}{001}
\newcommand{\GeoKey}[1]{\textcolor{\csname colour#1\endcsname}{\textrm{#1}: $\csname record#1\endcsname$}}

\newcommand{\FigureTop}[1]{\hypertarget{#1-top}{}}
\makeatletter
\newcommand{\FigureLink}[1]{\def\@currentHref{#1-top}}
\makeatother

\makeatletter
\newenvironment{RuleFigure}{\par\addvspace{\intextsep}\noindent
  \begin{minipage}{\linewidth}\def\@captype{figure}}%
  {\end{minipage}\par\addvspace{\intextsep}}
\makeatother

\newcommand{\RuleRow}[2]{%
  \par\noindent\begin{minipage}[c]{0.92\linewidth}\centering
  #2
  \end{minipage}\hfill\makebox[0.07\linewidth][r]{(#1)}\par\vspace{0.2ex}}

\title{Minimum Presentations of Real and Complex Clifford Operators}
\author{Justin Makary}
\date{}
\def\titlerunning{Minimum Presentations of Real and Complex Clifford Operators}
\def\authorrunning{Justin Makary}
\def\event{QPL 2027}
\def\publicationstatus{}

\begin{document}
\maketitle

\begin{abstract}
We determine the minimum number of equations presenting real and complex
Clifford operators on fixed gate signatures, with exact phases and no
ancillas. With ordered wires the minima are ten and eight, respectively;
with structural wire permutations both minima are seven. An arity
filtration separates the equations needed at each wire count. Gate
counts, single-qubit axis permutations, and determinant signs give the
lower bounds, while explicit circuit derivations establish completeness
of lists attaining them. For ordered wires, Bass--Serre theory gives
finite generating sets for the identities left after imposing
lower-arity equations; we used these to help construct the lists.
\end{abstract}

\section{Introduction}\label{sec:intro}
Clifford operators are basic ingredients of stabilizer error correction
and fault-tolerant quantum computation \cite[Chapters~3 and~5]{gottesmanStabilizer}.
Circuit presentations support verification by local equations: soundness
preserves operators, and completeness derives every equality. Selinger
gave a complete complex Clifford presentation \cite{selingerClifford};
Makary--Ross--Selinger gave a real one \cite{makaryReal}.

We determine the minimum equation counts on these fixed gate signatures.
Minimum cardinality is stronger than irredundancy: showing that no equation
can be deleted does not exclude a smaller, different complete list.

Fewer rules mean fewer rule choices in rewriting and proof search, while a
minimum presentation determines how many equations each wire count needs.
By Theorem~\ref{thm:arity-filtration}, these requirements depend on the
signature, structural laws, and exact semantics, rather than a particular
list. We minimize equation count, not equation size; fewer rules need not
give shorter derivations or faster proof search. We compare ordered wires
with the symmetric setting, where wire permutations are structural.

\begin{theorem}[Minimum Clifford presentations]\label{thm:headline}
With exact phases and no wire borrowing or discarding, the minimum numbers
of fixed-arity equations in sound and complete presentations on the signatures
$(-1,H,Z,CZ)$ and $(\omega,H,S,CZ)$ are as follows.
\begin{center}
\begin{tabular}{@{}lcccc@{}}\toprule
&\multicolumn{2}{c}{Ordered wires}&\multicolumn{2}{c}{Symmetric}\\
Family&Minimum&Arity profile&Minimum&Arity profile\\\midrule
Real Clifford&10&$(1,3,4,2)$&7&$(1,3,2,1)$\\
Complex Clifford&8&$(1,3,3,1)$&7&$(1,3,2,1)$\\\bottomrule
\end{tabular}
\end{center}
The profiles count equations on zero, one, two, and three wires.
The ordered lists in Figure~\ref{fig:ordered-rules} and the symmetric
lists in Section~\ref{app:symmetric-minima} attain these bounds.
These minima hold with or without formal inverses (Appendix~\ref{app:symmetric-checks}).
\end{theorem}

The ordered and symmetric cases are proved in
Theorems~\ref{thm:ordered-minima} and~\ref{thm:symmetric}, respectively.
For the lower bounds, we impose all valid equations on fewer wires and
study the remaining kernel of evaluation. Characters of this kernel
that are invariant under circuit contexts bound the number of new
equations required. For completeness, two supplements derive the earlier
complete rule sets from our lists.

\paragraph{Relation to earlier work.}
We use Selinger's strict spatial monoidal convention for ordered wires
\cite[Section~2]{selingerClifford}, combining sequential and tensor
composition as in Lafont \cite{lafontBoolean}. Blake's structural-SWAP
presentations have ten real and eight complex equations
\cite[Figures~2--3]{blake}. Each list is proved independent: no equation
is derivable from the others \cite[Theorem~37(1--2)]{blake}.
Our seven-rule lists attain the minima under the same convention, showing
that these independent lists are not of minimum cardinality.
His CNOT primitive and our CZ are interdefinable without changing arities
or equation counts (Section~\ref{app:symmetric-completeness}).

Independence of axioms has been studied for stabilizer ZX diagrams
\cite{backensMinimalZX} and general quantum circuits
\cite{clementMinimal}.
Normal closure and Bass--Serre theory \cite{lyndonSchupp,serreTrees}
support the construction behind our ordered lists; compare
Bian--Selinger's amalgamated-product approach to three-qubit Clifford+$CS$
\cite{bianSelingerCS}.

Sections~\ref{sec:presentations}--\ref{sec:geometric-lower} establish the
ordered minima, Section~\ref{sec:symmetric} the symmetric minima, and
Section~\ref{sec:models} the construction behind the lists. Detailed verifications
appear in Appendices~\ref{app:filtration}--\ref{app:unary}; Supplements~A
and~B give the completeness derivations.

\section{Conventions and minimum relation lists}\label{sec:presentations}
\label{sec:syntax}

\subsection{Structural laws and the counting convention}

Objects are nonnegative integers, representing ordered wire counts. Every primitive is an endomorphism, tensor product adds wire counts, and sequential composition preserves them. For the ordered problem, the syntax is the free strict spatial monoidal groupoid on the chosen signature. In addition to associativity, units, inverses, and the interchange law, the structural laws include the \emph{spatial scalar law}
\begin{equation*}
\lambda\otimes I_n=I_n\otimes\lambda
\qquad(\lambda:0\to0).
% check-id: eq:spatial
\end{equation*}
This identifies scalar placements on different sides of a wire, which ordinary monoidal interchange alone does not do. Scalars form one common central subgroup at each positive arity.

The legal primitive binary placements are
\[
I_a\otimes CZ\otimes I_b,
\qquad a,b\ge0.
\]
Thus $CZ$ acts on adjacent wires, as in \cite[Remark~4.1]{selingerClifford}.
Nonadjacent gates and wire permutations must be expressed as circuits;
SWAP and reflection are not structural rules in the ordered setting.
Derivations preserve wire count: ancillary preparation or elimination,
discarding, cups, caps, and wire cancellation are unavailable.

For the symmetric setting, wire permutations are structural, with their
involutivity, coherence, and naturality laws. A structural crossing is
therefore not an additional primitive gate whose identities are counted.

\begin{definition}[Counted equation]
A local equation is one equality $U=V$ between two specified words of a specified finite arity. Its legal tensor placements and sequential contexts are consequences of that equation. Reflected patterns, alternative equations, and unbounded-arity schemata are not bundled into one counted equation. The displayed arity is the common number of input and output wires.
\end{definition}

Circuit diagrams are read from left to right, with wires numbered from
top to bottom. Independent gates are stacked using spatial interchange.
Algebraic products use ordinary matrix order: if diagram columns are
$g_1,\ldots,g_m$, their operator is $g_m\cdots g_1$.

\subsection{Exact semantics}

Write $\Fsp(\Sigma)$ for the free syntax and
\[
F_n=\Aut_{\Fsp(\Sigma)}(n).
\]
Evaluation replaces each gate by its matrix and interprets sequential and
parallel composition as matrix multiplication and tensor product. This gives
a surjective group homomorphism $J_n:F_n\twoheadrightarrow G_n$, where
$G_n=\im J_n$ is the group of $n$-qubit operators generated by the chosen
gates. The primitive matrices are
\[
H=\frac1{\sqrt2}\begin{pmatrix}1&1\\1&-1\end{pmatrix},\quad
Z=\begin{pmatrix}1&0\\0&-1\end{pmatrix},\quad
S=\begin{pmatrix}1&0\\0&i\end{pmatrix},\quad
CZ=\operatorname{diag}(1,1,1,-1).
\]
Here $\omega=(1+i)/\sqrt2$. The real scalar group is $C_2=\{\pm I\}$; the complex scalar group is $C_8=\langle\omega I\rangle$. These phases are part of semantic equality.

\subsection{Ordered presentations}
The real list is
\[
\boxed{R1,R2,R3,R4,R5,R10,R11,R12,R_\ast,R16},
\]
and the complex list is
\[
\boxed{C1,C2,C3,C4,C5,C10,C11,C14}.
\]
The $R$ labels are retained from Makary--Ross--Selinger's Figure~1
\cite{makaryReal}; the $C$ labels are retained from Selinger's Figure~8
\cite{selingerClifford}. This identifies each retained equation in its
source presentation. The additional real ternary equation is labeled
$R_\ast$.

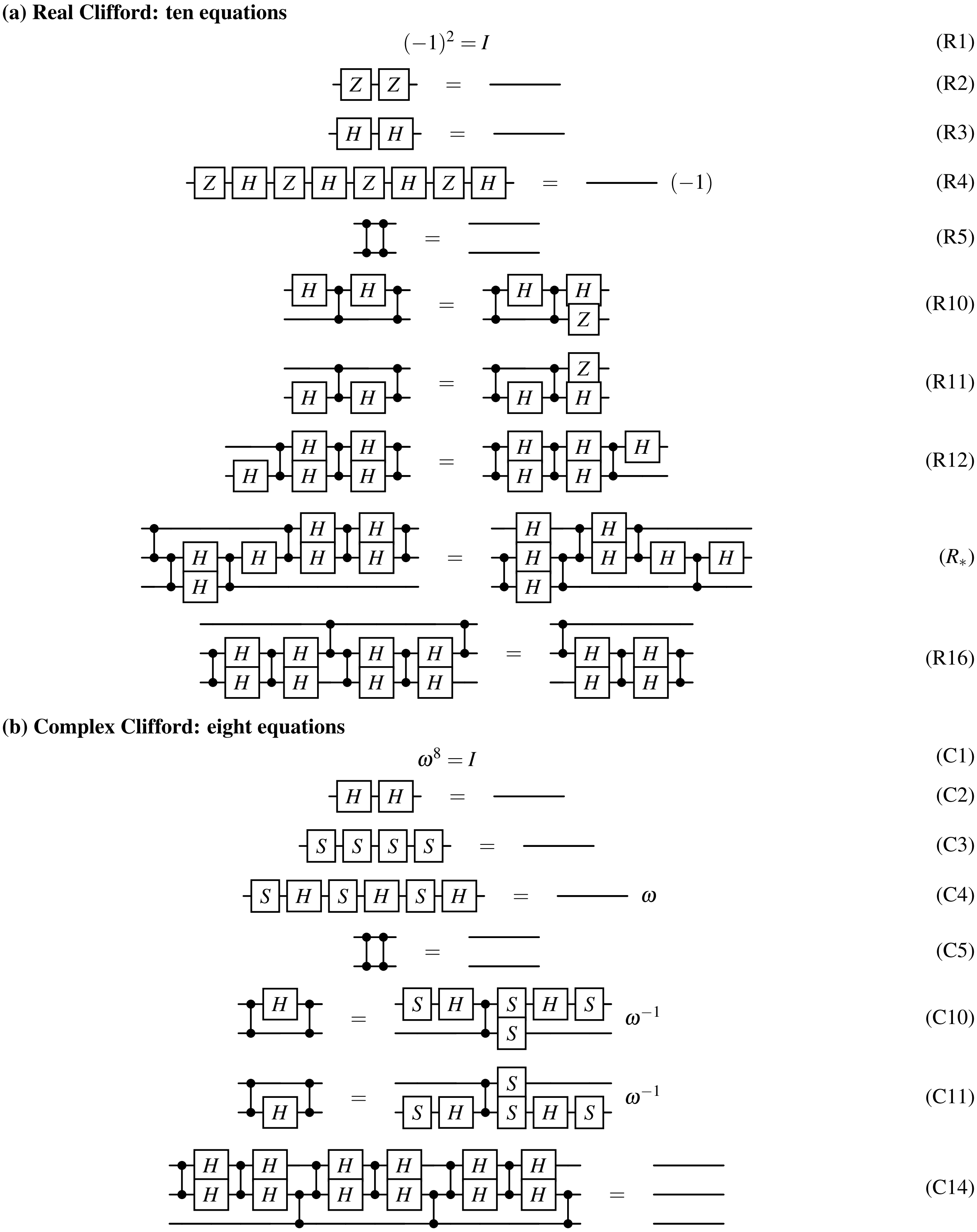
\begin{figure}[p]
\FigureTop{fig:ordered-rules}
\small
\setlength{\parskip}{0pt}
% BEGIN FIGURE SOURCE minimum_real_rules.tex
\noindent\textbf{(a) Real Clifford: ten equations}\par
\par\vspace{0.35ex}
\RuleRow{R1}{
$(-1)^2=I$
}
\par\vspace{0.35ex}
\RuleRow{R2}{
\begin{quantikz}[column sep=0.13cm,row sep={0.48cm,between origins},align equals at=1]
\qw & \gate{Z} & \gate{Z} & \qw
\end{quantikz}\quad$=$\quad \begin{quantikz}[column sep=1.15cm,row sep={0.48cm,between origins},align equals at=1]
\qw & \qw
\end{quantikz}
}
\RuleRow{R3}{
\begin{quantikz}[column sep=0.13cm,row sep={0.48cm,between origins},align equals at=1]
\qw & \gate{H} & \gate{H} & \qw
\end{quantikz}\quad$=$\quad \begin{quantikz}[column sep=1.15cm,row sep={0.48cm,between origins},align equals at=1]
\qw & \qw
\end{quantikz}
}
\RuleRow{R4}{
\begin{quantikz}[column sep=0.13cm,row sep={0.48cm,between origins},align equals at=1]
\qw & \gate{Z} & \gate{H} & \gate{Z} & \gate{H} & \gate{Z} & \gate{H} & \gate{Z} & \gate{H} & \qw
\end{quantikz}\quad$=$\quad \begin{quantikz}[column sep=1.15cm,row sep={0.48cm,between origins},align equals at=1]
\qw & \qw
\end{quantikz}\;$(-1)$
}
\par\vspace{0.35ex}
\RuleRow{R5}{
\begin{quantikz}[column sep=0.13cm,row sep={0.48cm,between origins},align equals at=1.5]
\qw & \ctrl{1} & \ctrl{1} & \qw  \\
\qw & \control{} & \control{} & \qw
\end{quantikz}\quad$=$\quad \begin{quantikz}[column sep=1.15cm,row sep={0.48cm,between origins},align equals at=1.5]
\qw & \qw \\
\qw & \qw
\end{quantikz}
}
\RuleRow{R10}{
\begin{quantikz}[column sep=0.13cm,row sep={0.48cm,between origins},align equals at=1.5]
\qw & \gate{H} & \ctrl{1} & \gate{H} & \ctrl{1} & \qw  \\
\qw & \qw & \control{} & \qw & \control{} & \qw
\end{quantikz}\quad$=$\quad \begin{quantikz}[column sep=0.13cm,row sep={0.48cm,between origins},align equals at=1.5]
\qw & \ctrl{1} & \gate{H} & \ctrl{1} & \gate{H} & \qw  \\
\qw & \control{} & \qw & \control{} & \gate{Z} & \qw
\end{quantikz}
}
\RuleRow{R11}{
\begin{quantikz}[column sep=0.13cm,row sep={0.48cm,between origins},align equals at=1.5]
\qw & \qw & \ctrl{1} & \qw & \ctrl{1} & \qw  \\
\qw & \gate{H} & \control{} & \gate{H} & \control{} & \qw
\end{quantikz}\quad$=$\quad \begin{quantikz}[column sep=0.13cm,row sep={0.48cm,between origins},align equals at=1.5]
\qw & \ctrl{1} & \qw & \ctrl{1} & \gate{Z} & \qw  \\
\qw & \control{} & \gate{H} & \control{} & \gate{H} & \qw
\end{quantikz}
}
\RuleRow{R12}{
\begin{quantikz}[column sep=0.13cm,row sep={0.48cm,between origins},align equals at=1.5]
\qw & \qw & \ctrl{1} & \gate{H} & \ctrl{1} & \gate{H} & \ctrl{1} & \qw  \\
\qw & \gate{H} & \control{} & \gate{H} & \control{} & \gate{H} & \control{} & \qw
\end{quantikz}\quad$=$\quad \begin{quantikz}[column sep=0.13cm,row sep={0.48cm,between origins},align equals at=1.5]
\qw & \ctrl{1} & \gate{H} & \ctrl{1} & \gate{H} & \ctrl{1} & \gate{H} & \qw  \\
\qw & \control{} & \gate{H} & \control{} & \gate{H} & \control{} & \qw & \qw
\end{quantikz}
}
\par\vspace{0.35ex}
\RuleRow{$R_\ast$}{
\begin{quantikz}[column sep=0.13cm,row sep={0.48cm,between origins},align equals at=2]
\qw & \ctrl{1} & \qw      & \qw      & \qw      & \qw      & \ctrl{1} & \gate{H} & \ctrl{1} & \gate{H} & \ctrl{1} & \qw  \\
\qw & \control{} & \ctrl{1} & \gate{H} & \ctrl{1} & \gate{H} & \control{} & \gate{H} & \control{} & \gate{H} & \control{} & \qw  \\
\qw & \qw      & \control{} & \gate{H} & \control{} & \qw      & \qw      & \qw      & \qw      & \qw      & \qw      & \qw
\end{quantikz}\quad$=$\quad
\begin{quantikz}[column sep=0.13cm,row sep={0.48cm,between origins},align equals at=2]
\qw & \qw      & \gate{H} & \qw      & \ctrl{1} & \gate{H} & \ctrl{1} & \qw      & \qw      & \qw & \qw \\
\qw & \ctrl{1} & \gate{H} & \ctrl{1} & \control{} & \gate{H} & \control{} & \gate{H} & \ctrl{1} & \gate{H} & \qw \\
\qw & \control{} & \gate{H} & \control{} & \qw      & \qw      & \qw      & \qw      & \control{} & \qw & \qw
\end{quantikz}
}
\RuleRow{R16}{
\begin{quantikz}[column sep=0.13cm,row sep={0.48cm,between origins},align equals at=2]
\qw & \qw & \qw & \qw & \qw & \ctrl{1} & \qw & \qw & \qw & \qw & \ctrl{1} & \qw  \\
\qw & \ctrl{1} & \gate{H} & \ctrl{1} & \gate{H} & \control{} & \ctrl{1} & \gate{H} & \ctrl{1} & \gate{H} & \control{} & \qw  \\
\qw & \control{} & \gate{H} & \control{} & \gate{H} & \qw & \control{} & \gate{H} & \control{} & \gate{H} & \qw & \qw
\end{quantikz}\quad$=$\quad
\begin{quantikz}[column sep=0.13cm,row sep={0.48cm,between origins},align equals at=2]
\qw & \ctrl{1} & \qw & \qw & \qw & \qw & \qw  \\
\qw & \control{} & \gate{H} & \ctrl{1} & \gate{H} & \ctrl{1} & \qw  \\
\qw & \qw & \gate{H} & \control{} & \gate{H} & \control{} & \qw
\end{quantikz}
}
% END FIGURE SOURCE minimum_real_rules.tex

\vspace{1ex}
% BEGIN FIGURE SOURCE minimum_complex_rules.tex
\noindent\textbf{(b) Complex Clifford: eight equations}\par
\par\vspace{0.35ex}
\RuleRow{C1}{
$\omega^8=I$
}
\par\vspace{0.35ex}
\RuleRow{C2}{
\begin{quantikz}[column sep=0.13cm,row sep={0.48cm,between origins},align equals at=1]
\qw & \gate{H} & \gate{H} & \qw
\end{quantikz}\quad$=$\quad \begin{quantikz}[column sep=1.15cm,row sep={0.48cm,between origins},align equals at=1]
\qw & \qw
\end{quantikz}
}
\RuleRow{C3}{
\begin{quantikz}[column sep=0.13cm,row sep={0.48cm,between origins},align equals at=1]
\qw & \gate{S} & \gate{S} & \gate{S} & \gate{S} & \qw
\end{quantikz}\quad$=$\quad \begin{quantikz}[column sep=1.15cm,row sep={0.48cm,between origins},align equals at=1]
\qw & \qw
\end{quantikz}
}
\RuleRow{C4}{
\begin{quantikz}[column sep=0.13cm,row sep={0.48cm,between origins},align equals at=1]
\qw & \gate{S} & \gate{H} & \gate{S} & \gate{H} & \gate{S} & \gate{H} & \qw
\end{quantikz}\quad$=$\quad \begin{quantikz}[column sep=1.15cm,row sep={0.48cm,between origins},align equals at=1]
\qw & \qw
\end{quantikz}\;$\omega$
}
\par\vspace{0.35ex}
\RuleRow{C5}{
\begin{quantikz}[column sep=0.13cm,row sep={0.48cm,between origins},align equals at=1.5]
\qw & \ctrl{1} & \ctrl{1} & \qw  \\
\qw & \control{} & \control{} & \qw
\end{quantikz}\quad$=$\quad \begin{quantikz}[column sep=1.15cm,row sep={0.48cm,between origins},align equals at=1.5]
\qw & \qw \\
\qw & \qw
\end{quantikz}
}
\RuleRow{C10}{
\begin{quantikz}[column sep=0.13cm,row sep={0.48cm,between origins},align equals at=1.5]
\qw & \ctrl{1} & \gate{H} & \ctrl{1} & \qw  \\
\qw & \control{} & \qw & \control{} & \qw
\end{quantikz}\quad$=$\quad \begin{quantikz}[column sep=0.13cm,row sep={0.48cm,between origins},align equals at=1.5]
\qw & \gate{S} & \gate{H} & \ctrl{1} & \gate{S} & \gate{H} & \gate{S} & \qw  \\
\qw & \qw & \qw & \control{} & \gate{S} & \qw & \qw & \qw
\end{quantikz}\;$\omega^{-1}$
}
\RuleRow{C11}{
\begin{quantikz}[column sep=0.13cm,row sep={0.48cm,between origins},align equals at=1.5]
\qw & \ctrl{1} & \qw & \ctrl{1} & \qw  \\
\qw & \control{} & \gate{H} & \control{} & \qw
\end{quantikz}\quad$=$\quad \begin{quantikz}[column sep=0.13cm,row sep={0.48cm,between origins},align equals at=1.5]
\qw & \qw & \qw & \ctrl{1} & \gate{S} & \qw & \qw & \qw  \\
\qw & \gate{S} & \gate{H} & \control{} & \gate{S} & \gate{H} & \gate{S} & \qw
\end{quantikz}\;$\omega^{-1}$
}
\par\vspace{0.35ex}
\RuleRow{C14}{
\begin{quantikz}[column sep=0.13cm,row sep={0.48cm,between origins},align equals at=2]
\qw & \ctrl{1} & \gate{H} & \ctrl{1} & \gate{H} & \qw & \ctrl{1} & \gate{H} & \ctrl{1} & \gate{H} & \qw & \ctrl{1} & \gate{H} & \ctrl{1} & \gate{H} & \qw & \qw  \\
\qw & \control{} & \gate{H} & \control{} & \gate{H} & \ctrl{1} & \control{} & \gate{H} & \control{} & \gate{H} & \ctrl{1} & \control{} & \gate{H} & \control{} & \gate{H} & \ctrl{1} & \qw  \\
\qw & \qw & \qw & \qw & \qw & \control{} & \qw & \qw & \qw & \qw & \control{} & \qw & \qw & \qw & \qw & \control{} & \qw
\end{quantikz}\quad$=$\quad
\begin{quantikz}[column sep=1.15cm,row sep={0.48cm,between origins},align equals at=2]
\qw & \qw \\
\qw & \qw \\
\qw & \qw
\end{quantikz}
}
% END FIGURE SOURCE minimum_complex_rules.tex

\caption{Minimum ordered presentations of real and complex Clifford operators. The equations are grouped by arity; labels identify the retained source rules and the additional real equation $R_\ast$.}
\FigureLink{fig:ordered-rules}
\label{fig:ordered-rules}
\label{fig:realmin-low}\label{fig:realmin-bin}\label{fig:realmin-tri}
\label{fig:complexmin-low}\label{fig:complexmin-bin}\label{fig:complexmin-tri}
\end{figure}

Wire permutations already have Clifford implementations. Making SWAP
structural makes their wiring laws available without counted equations,
so lower-bound records must also respect these extra contexts.
Section~\ref{sec:symmetric} gives the resulting seven-rule lists and proofs.

\section{Soundness and completeness of the ordered lists}\label{sec:completeness}\label{sec:calculations}

\subsection{Soundness}
\begin{proposition}\label{prop:soundness}
Every equation in the two ordered lists is sound for its exact
operator semantics.
\end{proposition}
\begin{proof}
The retained equations are sound by the cited presentations
\cite[Figure~1]{makaryReal}\cite[Figure~8]{selingerClifford}.
For $R_\ast$, direct multiplication of the generator matrices shows
that both sides agree exactly. Hence both ordered lists are sound.
\end{proof}

\subsection{Completeness by explicit circuit derivations}
Supplement~A, \emph{Circuit derivations for real and complex Clifford
presentations}, recovers the omitted source equations:
\begin{center}
\begin{tabular}{@{}lll@{}}\toprule
Family&Retained source equations&Derived in Supplement A\\\midrule
Real&$R1$--$R5$, $R10$--$R12$, $R16$&$R6$--$R9$, $R13$--$R15$\\
Complex&$C1$--$C5$, $C10$, $C11$, $C14$&$C6$--$C9$, $C12$, $C13$, $C15$\\\bottomrule
\end{tabular}
\end{center}
The derivations first establish binary transport identities, then
recover the ternary commutation, mixed, and order-three equations.
The complex case derives the Hadamard identity retained as $R12$ in
the real case; this identity and local phase identities organize the
longer $C15$ deduction. Each identity is proved from its own family's
rules before use; the real derivations also use $R_\ast$.
The proof index on page~1 of Supplement~A locates every deduction.

\FloatBarrier
\begin{proposition}\label{prop:complete}
The two ordered lists are complete at every wire count.
\end{proposition}
\begin{proof}
Each supplementary derivation uses only the corresponding proposed
list and structural spatial laws, on the displayed number of wires.
Replace each use of a source equation in the completeness theorems of
Makary--Ross--Selinger \cite[Proposition~5.7]{makaryReal} and Selinger
\cite[Proposition~7.1]{selingerClifford} by its derivation. This proves
ordered completeness at every width.
\end{proof}
The supplements supply the circuit proofs, with explicit insertions and
cancellations and implicit spatial interchange.

\section{Equational consequence and the arity filtration}
\label{sec:filtration}
For an equation $U=V$ on $n$ wires, its relator is $UV^{-1}\in F_n$.
Applying it inside a sequential context contributes a conjugate:
$(aUb)(aVb)^{-1}=aUV^{-1}a^{-1}$. Thus derivability is membership in
the normal closure of the legally placed relators, the subgroup of
products of their conjugates and inverses. Proposition~\ref{prop:normal} in Appendix~\ref{app:filtration}
proves this correspondence.

Grant every sound equation of arity less than $n$. Let $N_{<n}$ be the
normal closure in $F_n$ of all their legal placements, and put
\[
 A_n=F_n/N_{<n},\qquad \pi_n:A_n\twoheadrightarrow G_n,\qquad
 K_n=\ker\pi_n,\qquad
 \nu_n=\min\{|S|:\Ncl_{A_n}(S)=K_n\}.
\]
The map $\pi_n$ is the evaluation homomorphism induced by $J_n$ on
the quotient $A_n$. It is well defined because every equation imposed
in forming the quotient is sound.
Here $A_n$ contains circuits modulo all lower-arity identities.
The kernel $K_n$ records the identities
still to be proved after those equations are imposed. This definition grants
\emph{every} valid lower-arity equation, independently of our chosen
lists. The same construction applies with structural wire permutations.

\begin{theorem}[Arity filtration]\label{thm:arity-filtration}
Suppose a finite sound and complete presentation $\mathcal T$ is known and
every equation of $\mathcal T$ has displayed arity at most $m$.
Then each $\nu_n$ for $0\leq n\leq m$ is finite, $K_n=\{e\}$ for $n>m$,
and the minimum cardinality of a finite sound and complete presentation is
\[
\mu=\sum_{n=0}^{m}\nu_n.
\]
Every complete presentation has at least $\nu_n$ equations of displayed
arity $n$. Conversely, choose $\nu_n$ elements normally generating $K_n$
in $A_n$, and choose sound arity-$n$ equations whose circuit relators
represent those elements in $A_n$.
The union of these choices is complete and attains the minimum.
\end{theorem}
\begin{proof}
A derivation on $n$ wires can use only equations of arity at most $n$.
In $A_n$ all smaller-arity equations already vanish, so the equations
of arity exactly $n$ in any complete list must normally generate $K_n$.
Each contributes one relator and its conjugates. This forces at least
$\nu_n$ equations at that arity, even if the competing list also has
higher-arity equations. Applying the argument to $\mathcal T$ proves
finiteness, and gives $K_n=\{e\}$ above $m$.

Conversely, represent each chosen kernel generator by a circuit word $w$,
and impose the sound equation $w=I$, proceeding in increasing arity. At stage $n$ the quotient by the
previous stages is $A_n$, and the new equations kill $K_n$. This derives
every equation of $\mathcal T$ at its own arity and hence transfers its
all-width completeness. Appendix~\ref{app:filtration} gives the full induction.
\end{proof}

For Clifford circuits the source presentations have arity at most three.
It remains to bound $\nu_0,\ldots,\nu_3$. A three-wire rule cannot
replace a required two-wire rule: tensoring is permitted, but deleting
a spectator wire from a derivation is not.

\section{Geometric lower bounds}\label{sec:certificates}
\label{sec:geometric-lower}

At each arity we grant every valid equation on fewer wires and ask what
identities still require a new equation. Each identity word receives a
\emph{record} of bits preserved by the earlier equations. Concatenation
adds records modulo two, and conjugation leaves them unchanged. Thus
one equation and all its contextual applications supply at most one
vector. To force $d$ equations, we exhibit $d$ independent records.
A zero record need not imply derivability; completeness was proved
separately in Section~\ref{sec:completeness}.

These records are homomorphisms on the kernels $K_n$.
A \emph{sign character} multiplies signs under composition; encoding
$+1$ by $0$ and $-1$ by $1$ gives an additive bit. We construct the
records using gate counts, single-qubit axis permutations, determinants,
and permutations of quadratic forms.

\begin{lemma}[Context-invariant obstructions]\label{lem:geometric-obstruction}
If a surjective homomorphism $q:K_n\to\Ftwo^d$ satisfies
$q(aka^{-1})=q(k)$ for every $a\in A_n$ and $k\in K_n$, then
every complete presentation contains at least $d$ equations of arity $n$.
\end{lemma}
\begin{proof}
By \Cref{thm:arity-filtration}, the arity-$n$ relators must normally
generate $K_n$. If these relators are $r_1,\ldots,r_m$,
every kernel element is a product of their conjugates and inverses.
Its record therefore lies in the span of $q(r_1),\ldots,q(r_m)$.
Surjectivity forces $m\ge d$. In particular, a relation with several
nonzero coordinates still contributes only one vector.
\end{proof}

\subsection{Scalar and unary kernels}\label{sec:unary-records}
At arity zero the kernel is $m\mathbb Z$, with $m=2$ in the real case
and $m=8$ in the complex case. Each requires one scalar equation.
With that equation imposed, but no one-wire equations yet, the circuit
group is $C_2\times F(H,Z)$ for real circuits and $C_8\times F(H,S)$
for complex circuits. Here $F$ is the free group on the listed gates.

\begin{figure}[!ht]
\centering\FigureTop{fig:unary-records}
% Direct unary records: axis permutations, determinant phases, explicit scalar.
\begin{tikzpicture}[x=1cm,y=1cm,font=\small,>=Stealth]
\node[font=\bfseries] at (3.25,3.05) {Real unary circuits};
\node[font=\bfseries] at (10.7,3.05) {Complex unary circuits};
% Unoriented real axes: H exchanges X and Z; Z fixes both lines.
\draw[eqBlue,thick] (.55,1.65)--(2.35,1.65) (1.45,.9)--(1.45,2.4);
\node[eqBlue] at (2.58,1.65) {$X$};
\node[eqBlue] at (1.45,2.62) {$Z$};
\draw[eqBlue,<->,thick] (1.6,2.35) to[bend left=30]
  node[midway,above right,inner sep=1pt] {$H$} (2.3,1.8);
\node[font=\footnotesize] at (1.55,.58) {$Z$ fixes both axes};
\node[eqBlue,font=\footnotesize] at (1.55,.17) {$h$ is even};
% Determinants of the real one-wire matrices.
\node[circle,draw=eqGreen,fill=eqGreen!7,inner sep=3pt] (realplus) at (4.0,1.65) {$+1$};
\node[circle,draw=eqGreen,fill=eqGreen!7,inner sep=3pt] (realminus) at (5.9,1.65) {$-1$};
\draw[eqGreen,->,thick] (realplus) to[bend left=27]
  node[midway,above,font=\footnotesize] {$H,Z$} (realminus);
\draw[eqGreen,->,thick] (realminus) to[bend left=27]
  node[midway,below,font=\footnotesize] {$H,Z$} (realplus);
\node[font=\footnotesize] at (4.95,2.62) {Determinant};
\node[font=\footnotesize] at (4.95,.58) {$-I$ leaves it unchanged};
\node[eqGreen,font=\footnotesize] at (4.95,.17) {$h+z$ is even};
% Complex axes: H transposes X,Z and S transposes X,Y.
\draw[gray!65] (8.6,1.65)--(8.6,2.4)
  (8.6,1.65)--(7.9,1.1) (8.6,1.65)--(9.3,1.1);
\node[eqBlue] at (8.6,2.62) {$Z$};
\node[eqBlue] at (7.75,.98) {$X$};
\node[eqBlue] at (9.45,.98) {$Y$};
\draw[eqBlue,<->,thick] (8.45,2.35) to[bend right=25]
  node[midway,left,inner sep=1pt] {$H$} (7.96,1.25);
\draw[eqBlue,<->,thick] (7.98,.98) to[bend right=24]
  node[midway,below,inner sep=1pt] {$S$} (9.22,.98);
\node[eqBlue,font=\footnotesize] at (8.6,.17) {$h+s$ is even};
% Four determinant values, with positive quarter-turns for S and omega I.
\draw[eqGreen!40] (12.1,1.65) circle (.65);
\foreach \a in {12,102,192,282}{
  \draw[eqGreen,->,thick] ({12.1+.65*cos(\a)},{1.65+.65*sin(\a)})
    arc[start angle=\a,end angle=\a+65,radius=.65];
}
\node[fill=white,inner sep=1pt] at (12.75,1.65) {$1$};
\node[fill=white,inner sep=1pt] at (12.1,2.3) {$i$};
\node[fill=white,inner sep=1pt] at (11.45,1.65) {$-1$};
\node[fill=white,inner sep=1pt] at (12.1,1.0) {$-i$};
\node[font=\footnotesize] at (12.1,2.62) {Determinant};
\node[font=\footnotesize] at (12.1,1.65) {$\det$};
\node[font=\footnotesize] at (12.1,.58) {$S,\omega$: one step; $H$: two};
\node[eqGreen,font=\footnotesize] at (12.1,.17) {$2h+s+\phi\equiv0\pmod4$};
\draw[gray!30] (6.85,-.05)--(6.85,3.2);
\node[draw=eqAmber,rounded corners,fill=eqAmber!6,inner sep=4pt,font=\footnotesize]
  at (3.25,-.55) {$q_{\mathrm R,1}=(h/2,z/2,\phi)\pmod2$};
\node[draw=eqAmber,rounded corners,fill=eqAmber!6,inner sep=4pt,font=\footnotesize]
  at (10.7,-.55) {$q_{\mathrm C,1}=((h+s)/2,(2h+s+\phi)/4,\phi)\pmod2$};
\end{tikzpicture}
\caption{Unary records from axis exchanges and determinants. The
constraints shown hold for identity words. Signed counts distinguish a
gate followed by its inverse from two positive gate occurrences.}
\FigureLink{fig:unary-records}\label{fig:unary-records}
\end{figure}
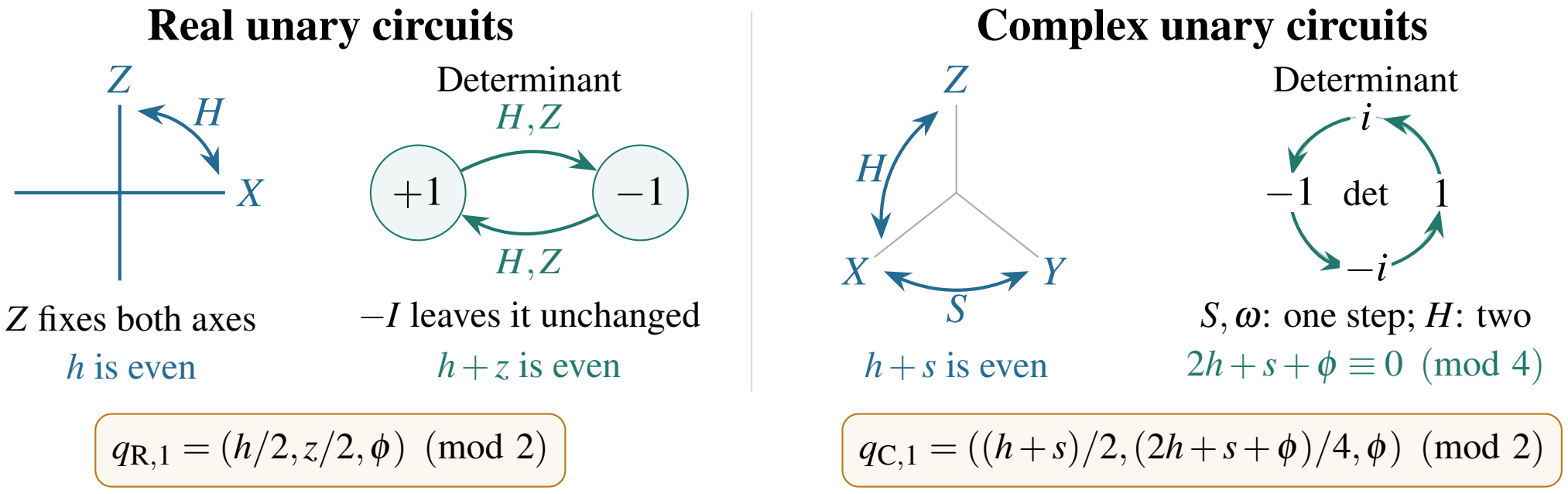

For an identity word $w\in K_1$, use signed gate counts: a formal
inverse contributes $-1$. Write $h,z,s$ for the counts of $H,Z,S$,
and $\phi$ for the explicit scalar exponent, in $(-1)^\phi$ or
$\omega^\phi$. This exponent records the scalar written in the word,
whose entire operator is $I$. Figure~\ref{fig:unary-records} illustrates
the axis and determinant constraints used below.

For real circuits, $H$ exchanges the unoriented Pauli axes $X,Z$,
while $Z$ fixes each. An identity word therefore has even $h$.
Since $\det H=\det Z=-1$ and $\det(-I)=1$, it also has even
$h+z$, hence even $z$. Dividing before taking parity gives
\begin{equation*}% check-id: eq:geometric-real-unary
q_{\mathrm R,1}(w)=\left(\frac h2,\frac z2,\phi\right)\pmod2.
\end{equation*}
The first two bits detect an odd number of pairs of the respective
gates. The last detects an odd explicit scalar correction.

For complex circuits, $H$ exchanges the unoriented Pauli axes $X,Z$,
and $S$ exchanges $X,Y$. Both permutations are odd, so an identity word has
even $h+s$. Also
\[
\det H=i^2,\qquad \det S=i,\qquad \det(\omega I)=i.
\]
Its determinant is therefore $i^{2h+s+\phi}=1$, so $2h+s+\phi$
is divisible by four. Define
\begin{equation*}% check-id: eq:geometric-complex-unary
q_{\mathrm C,1}(w)=\left(\frac{h+s}{2},
\frac{2h+s+\phi}{4},\phi\right)\pmod2.
\end{equation*}
These record the parity of half the axis-exchange count, a quarter
of the determinant exponent, and the explicit scalar exponent.

Both records are well defined after the scalar-order equation:
changing $\phi$ by $2$ in the real case or $8$ in the complex case
changes no bit. Adding eight to $\phi$ increases
$(2h+s+\phi)/4$ by two, preserving its parity. Signed counts add under multiplication and are unchanged by
cancellation or conjugation.
Thus the records are additive and invariant under circuit contexts.
No unary rewrite has been assumed.

The following words evaluate to $I$ by direct matrix multiplication:
\begingroup
\setlist[trivlist]{topsep=2pt,partopsep=0pt}
\begin{center}
\begin{tabular}{@{}lc@{\qquad}lc@{}}\toprule
Real identity word & $q_{\mathrm R,1}$ &
Complex identity word & $q_{\mathrm C,1}$\\\midrule
$H^2$ & $(1,0,0)$ & $H^2$ & $(1,1,0)$\\
$Z^2$ & $(0,1,0)$ & $S^4$ & $(0,1,0)$\\
$(-1)(HZ)^4$ & $(0,0,1)$ & $\omega^{-1}(HS)^3$ & $(1,0,1)$\\\bottomrule
\end{tabular}
\end{center}
\endgroup
Each triple of records is independent. Lemma~\ref{lem:geometric-obstruction} forces three
unary equations in either theory. The scalar-order equation fixes
the scalar's order, but does not identify mixed gate words with scalars.
Appendix~\ref{app:unary} gives an alternative proof using colored
spheres, which also establishes unary completeness.

\subsection{Binary kernels: single-qubit axes and orientation}\label{sec:binary-geometry}
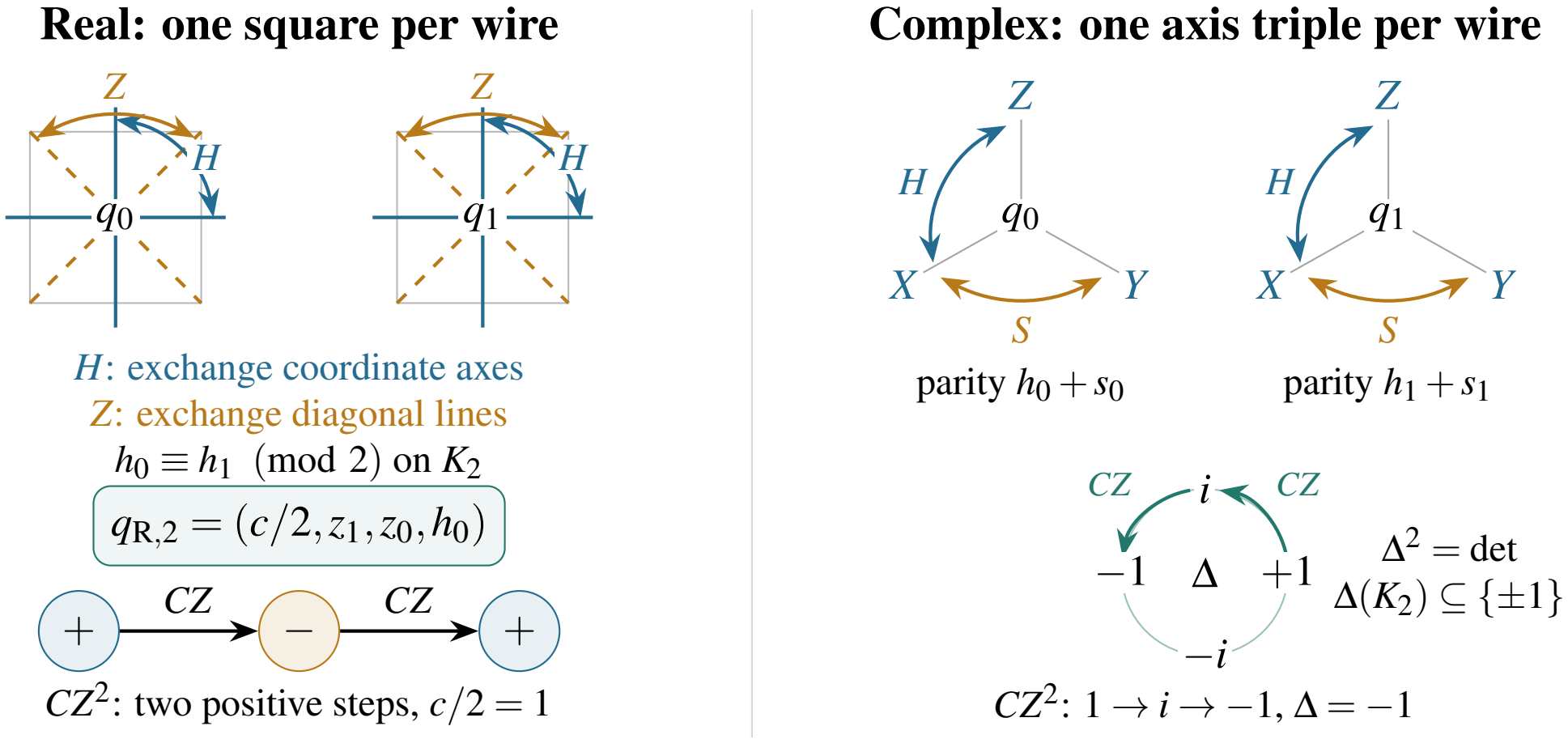
\begin{figure}[!t]
\centering\FigureTop{fig:geometric-binary}\begin{tikzpicture}[x=1cm,y=1cm,font=\small,>=Stealth]
\definecolor{geoBlue}{HTML}{246B91}
\definecolor{geoGold}{HTML}{B87918}
\definecolor{geoTeal}{HTML}{21786B}
\node[font=\bfseries] at (3,4.9) {Real: one square per wire};
\node[font=\bfseries] at (10.4,4.9) {Complex: one axis triple per wire};
\foreach \x/\j in {1.5/0,4.5/1}{
  \draw[gray!55] (\x-.7,2.65) rectangle (\x+.7,4.05);
  \draw[geoBlue,thick] (\x-.9,3.35)--(\x+.9,3.35) (\x,2.45)--(\x,4.25);
  \draw[geoGold,thick,dashed] (\x-.7,2.65)--(\x+.7,4.05) (\x-.7,4.05)--(\x+.7,2.65);
  \draw[geoBlue,<->,thick] (\x,4.15) to[bend left=35]
    node[pos=.55,right,font=\footnotesize,fill=white,inner sep=1pt] {$H$} (\x+.8,3.35);
  \draw[geoGold,<->,thick] (\x-.65,4) to[bend left=28]
    node[midway,above,font=\footnotesize] {$Z$} (\x+.65,4);
  \node[fill=white,inner sep=1pt] at (\x,3.35) {$q_{\j}$};
}
\node[geoBlue,font=\footnotesize] at (3,2.1) {$H$: exchange coordinate axes};
\node[geoGold,font=\footnotesize] at (3,1.72) {$Z$: exchange diagonal lines};
\node[font=\footnotesize] at (3,1.35) {$h_0\equiv h_1\pmod2$ on $K_2$};
\node[draw=geoTeal,rounded corners,fill=geoTeal!7,inner sep=4pt] at (3,.83)
 {$q_{\mathrm R,2}=(c/2,z_1,z_0,h_0)$};
\node[circle,draw=geoBlue,fill=geoBlue!10,inner sep=3pt] (rp) at (1.2,-.03) {$+$};
\node[circle,draw=geoGold,fill=geoGold!12,inner sep=3pt] (rm) at (3,-.03) {$-$};
\node[circle,draw=geoBlue,fill=geoBlue!10,inner sep=3pt] (rp2) at (4.8,-.03) {$+$};
\draw[->,thick] (rp) -- node[above,font=\footnotesize] {$CZ$} (rm);
\draw[->,thick] (rm) -- node[above,font=\footnotesize] {$CZ$} (rp2);
\node[font=\footnotesize] at (3,-.62) {$CZ^2$: two positive steps, $c/2=1$};
\foreach \x/\j in {8.9/0,11.9/1}{
  \draw[gray!70] (\x,3.35)--(\x,4.15) (\x,3.35)--(\x-.8,2.9) (\x,3.35)--(\x+.8,2.9);
  \node[geoBlue] at (\x,4.35) {$Z$};
  \node[geoBlue] at (\x-.95,2.8) {$X$};
  \node[geoBlue] at (\x+.95,2.8) {$Y$};
  \draw[geoBlue,<->,thick] (\x-.12,4.1) to[bend right=35]
    node[midway,left,font=\footnotesize] {$H$} (\x-.72,2.98);
  \draw[geoGold,<->,thick] (\x-.66,2.86) to[bend right=27]
    node[midway,below,font=\footnotesize] {$S$} (\x+.66,2.86);
  \node[fill=white,inner sep=1pt] at (\x,3.35) {$q_{\j}$};
  \node[font=\footnotesize] at (\x,1.98) {parity $h_{\j}+s_{\j}$};
}
\draw[geoTeal!45] (10.4,.45) circle (.68);
\draw[geoTeal,->,thick] (11.07,.57) arc[start angle=10,end angle=80,radius=.68];
\draw[geoTeal,->,thick] (10.28,1.12) arc[start angle=100,end angle=170,radius=.68];
\node[geoTeal,font=\scriptsize] at (11.17,1.17) {$CZ$};
\node[geoTeal,font=\scriptsize] at (9.63,1.17) {$CZ$};
\node[fill=white,inner sep=1pt] at (11.08,.45) {$+1$};
\node[fill=white,inner sep=1pt] at (10.4,1.13) {$i$};
\node[fill=white,inner sep=1pt] at (9.72,.45) {$-1$};
\node[fill=white,inner sep=1pt] at (10.4,-.23) {$-i$};
\node at (10.4,.45) {$\Delta$};
\node[align=center,font=\footnotesize] at (12.4,.45) {$\Delta^2=\det$\\$\Delta(K_2)\subseteq\{\pm1\}$};
\node[font=\footnotesize] at (10.4,-.62) {$CZ^2$: $1\to i\to-1$, $\Delta=-1$};
\draw[gray!30] (6.7,-.9)--(6.7,5.05);
\end{tikzpicture}
\caption{Binary records from single-qubit axes and determinants. The four
marked points represent the values of $\Delta$, whose square is the
operator determinant. The lower panels trace $CZ^2$, with odd signed
half-count and $\Delta=-1$.}
\FigureLink{fig:geometric-binary}\label{fig:geometric-binary}
\end{figure}

For an identity word $w\in K_2$, use the same signed gate counts.
Write $h_j,z_j,s_j$ for the counts of
$H_j,Z_j,S_j$, and $c$ for that of $CZ$.
Figure~\ref{fig:geometric-binary} shows the geometric records.

\begin{samepage}
For real circuits, consider the single-qubit gates on each wire.
As above, $H$ exchanges the unoriented Pauli axes $X,Z$, while $Z$
fixes each, giving the $H$-parity on that wire. For $Z$-parity, use
the diagonal lines spanned by $X+Z$ and $X-Z$: $Z$ exchanges them,
while $H$ fixes each. Thus every valid unary equation preserves
$h_j,z_j$ modulo two. These counts include only the single-qubit
gates; CZ gates do not contribute. We next obtain a separate record
from the CZ count.
\par\end{samepage}

\begin{samepage}
As two-qubit operators, the single-qubit real gates and scalars
have determinant $+1$,
whereas $CZ$ has determinant $-1$. Hence $c$ is even on an identity
word. Its signed half-count gives another bit, preserved by all unary
equations. Also $h_0\equiv h_1\pmod2$ on an identity word: a word with $m$ Hadamards
has matrix $2^{-m/2}M$ with $M$ integral, so equality to $I$ forces $m$
even. The four independent records are
\begin{equation*}% check-id: eq:geometric-real-binary
 q_{\mathrm R,2}(w)=(c/2,z_1,z_0,h_0)\pmod2.
\end{equation*}
\[
 q_{\mathrm R,2}(R5)=1000,\quad q_{\mathrm R,2}(R10)=0100,\quad
 q_{\mathrm R,2}(R11)=0010,\quad q_{\mathrm R,2}(R12)=0001.
\]
For example, $CZ^2=I$ has odd half-count, whereas the structural
cancellation $CZCZ^{-1}$ has signed count zero.
\par\end{samepage}

For complex circuits, the axis-permutation sign established above
gives the single-qubit gate parity $h_j+s_j$ on each wire. Every unary
equation preserves it. Separate parities are not preserved:
$(HS)^3=\omega I$ changes both.
For the third bit, define a multiplicative quantity on $A_2$ by
\[
 \Delta(U\otimes V)=\det(U)\det(V),\qquad \Delta(CZ)=i.
\]
Moving a scalar between $U,V$ cancels its determinant contributions,
so this is well defined. It retains the product of the single-qubit determinants before
tensoring squares it, and satisfies $\Delta(w)^2=\det(\pi_2(w))$.
Thus $\Delta=\pm1$ on the kernel. Its generator values are
$\Delta(\omega)=i$, $\Delta(H_j)=-1$, and $\Delta(S_j)=i$.
Encoding its sign as a bit gives
\begin{equation*}% check-id: eq:geometric-complex-binary
 q_{\mathrm C,2}(w)=\left(
 \frac{\phi+2(h_0+h_1)+s_0+s_1+c}{2},\ h_0+s_0,\ h_1+s_1
 \right)\pmod2.
\end{equation*}
Here $\phi$ is the signed scalar exponent. The numerator $N$ is even
on $K_2$, and $\Delta(w)=(-1)^{N/2}$. The exact equations give
\[
 q_{\mathrm C,2}(C5)=100,\qquad q_{\mathrm C,2}(C10)=001,
 \qquad q_{\mathrm C,2}(C11)=010.
\]
All coordinates are additive and unchanged by conjugation; the displayed
unit records prove surjectivity. Appendix~\ref{app:binary} verifies the
assignments and the witness counts, including their scalar corrections.

\subsection{Ternary kernels: block signs and six quadratic forms}
\label{sec:ternary-geometry}
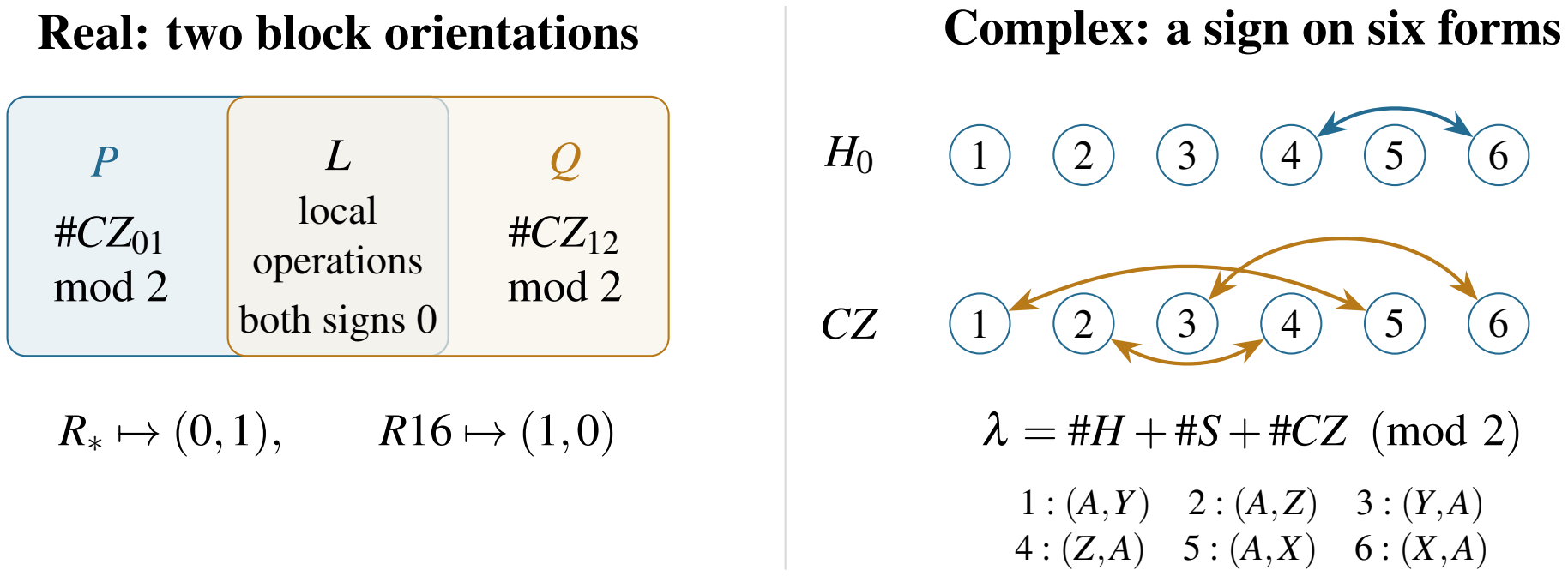
\begin{figure}[htbp]
\centering\FigureTop{fig:geometric-ternary}\begin{tikzpicture}[x=1cm,y=1cm,font=\small,>=Stealth]
\definecolor{geoBlue}{HTML}{246B91}
\definecolor{geoGold}{HTML}{B87918}
\node[font=\bfseries] at (3.05,3.8) {Real: two block orientations};
\draw[rounded corners,draw=geoBlue,fill=geoBlue!9] (.5,1.3) rectangle (3.9,3.3);
\draw[rounded corners,draw=geoGold,fill=geoGold!9,fill opacity=.7] (2.2,1.3) rectangle (5.6,3.3);
\node[geoBlue] at (1.25,2.8) {$P$};
\node[geoGold] at (4.8,2.8) {$Q$};
\node[align=center] at (1.3,2.05) {$\#CZ_{01}$\\mod $2$};
\node[align=center] at (4.8,2.05) {$\#CZ_{12}$\\mod $2$};
\node at (3.05,2.85) {$L$};
\node[align=center,font=\footnotesize] at (3.05,2.2) {local\\operations};
\node[font=\footnotesize] at (3.05,1.55) {both signs $0$};
\node at (3.05,.7) {$R_\ast\mapsto(0,1),\qquad R16\mapsto(1,0)$};
\node[font=\bfseries] at (10.1,3.8) {Complex: a sign on six forms};
\foreach \y/\lab in {2.85/H_0,1.55/CZ}{
  \node at (7,\y) {$\lab$};
  \foreach \i in {1,...,6}{
    \node[circle,draw=geoBlue,fill=white,inner sep=2pt,font=\footnotesize] (n\lab\i) at (7.2+.8*\i,\y) {\i};
  }
}
\draw[geoBlue,<->,thick] (nH_04) to[bend left=35] (nH_06);
\draw[geoGold,<->,thick] (nCZ1) to[bend left=24] (nCZ5);
\draw[geoGold,<->,thick] (nCZ2) to[bend right=30] (nCZ4);
\draw[geoGold,<->,thick] (nCZ3) to[bend left=48] (nCZ6);
\node at (10.1,.7) {$\lambda=\#H+\#S+\#CZ\pmod2$};
\node[font=\scriptsize] at (10.1,.15) {$1:(A,Y)\quad 2:(A,Z)\quad 3:(Y,A)$};
\node[font=\scriptsize] at (10.1,-.2) {$4:(Z,A)\quad 5:(A,X)\quad 6:(X,A)$};
\draw[gray!30] (6.5,-.35)--(6.5,4);
\end{tikzpicture}
\caption{Ternary obstructions.
Real: the two overlapping binary blocks retain separate orientation
signs; both are trivial on their overlap of local operations.
Complex: the legend identifies each form by its marked labels on
wires $0,1$; $A$ means all three Pauli labels are marked.
$H_0$ exchanges one pair and $CZ$ three pairs, both with odd sign.
These permutations determine the single sign character $\lambda$.}
\FigureLink{fig:geometric-ternary}\label{fig:geometric-ternary}
\end{figure}

All valid binary equations are now available. For real circuits use
the ordinary $CZ$ parity on each adjacent pair:
\begin{equation*}% check-id: eq:geometric-real-ternary
 q_{\mathrm R,3}(w)=(\#CZ_{01},\#CZ_{12})\pmod2.
\end{equation*}
Every true binary equation preserves $CZ$ parity by the determinant
calculation above. A binary equation placed on $01$ preserves
$\#CZ_{01}$ parity and does not touch $\#CZ_{12}$; placement on $12$
behaves conversely.
In Figure~\ref{fig:geometric-ternary}, $P,Q$ are the binary blocks on $01,12$,
and $L$ is their common subgroup of \emph{local operations}, meaning
tensor products of single-qubit operators from the same theory. Both signs vanish on $L$.
They therefore survive all lower-arity rewrites and structural laws.
The exact equations give
\[
 q_{\mathrm R,3}(R_\ast)=01,\qquad q_{\mathrm R,3}(R16)=10.
\]
Indeed, the two sides have $(\#CZ_{01},\#CZ_{12})=(4,2)$ and $(2,3)$
for $R_\ast$, and $(2,4)$ and $(1,2)$ for $R16$.
Two ternary equations are necessary.

In the complex case, $\det(\omega I_4)=-1$, so the determinant sign is
already nontrivial on the scalar operators shared by the two binary blocks.
We instead use a permutation sign. Color the two-qubit Pauli labels
$v=(x,z)\in\Ftwo^2\oplus\Ftwo^2$ by quadratic refinements:
\[
 q(v+w)=q(v)+q(w)+[v,w],\qquad
 [(x,z),(x',z')]=x\cdot z'+z\cdot x'.
\]
The bracket is zero for commuting Paulis and one for anticommuting
Paulis. Mark a label when $q$ assigns it $1$. On one wire,
$q(X)+q(Y)+q(Z)=1$, so the marked labels are $X$, $Y$, $Z$, or all
three. Labels on different wires commute, so two one-wire markings
combine by $q(v_0\oplus v_1)=q_0(v_0)+q_1(v_1)$. This gives all
sixteen refinements. Exactly six combine an all-marked pattern on one
wire with a single-marked pattern on the other. Each has
$1\cdot3+3\cdot1=6$ zero-colored labels; the other ten have ten zeros.
Clifford conjugation permutes Pauli labels and preserves the refinement
condition and the number of zeros. It therefore permutes these six
objects, identified in Figure~\ref{fig:geometric-ternary}.

On them each $H$ or $S$ exchanges one pair, while $CZ$ exchanges three
pairs (Figure~\ref{fig:geometric-ternary}). For example, $CZ$ sends
form~1 to form~5: since $X_1$ is sent to $Z_0X_1$, its marking changes
from $0$ to $1$, while those of $X_0,Z_0,Z_1$ stay fixed.
All these generator permutations are odd.
Consequently the sign of the action of any binary Clifford is
\begin{equation*}% check-id: eq:geometric-complex-ternary
 \lambda(w)=\#H+\#S+\#CZ\pmod2,
\end{equation*}
with scalar weight zero. This is the classical isomorphism
$\mathrm{Sp}(4,2)\cong S_6$; $\lambda$ is its sign character.
Every valid binary equation preserves this sign, so the same count on
three wires descends to $A_3$ and is
context invariant. The exact identity
\[
 C14:\quad(CZ_{12}H_0H_1CZ_{01}H_0H_1CZ_{01})^3=I
\]
has twelve Hadamards and nine $CZ$ gates, hence odd record. This proves
surjectivity on $K_3$ and forces one ternary equation. Appendix~\ref{app:forms}
constructs the forms explicitly and verifies every generator permutation.

\begin{proposition}[Ordered geometric lower bounds]\label{prop:geometric-lower}
The ordered real kernels have surjective context-invariant
records of dimensions $3,4,2$ at arities $1,2,3$; the complex kernels
have such records of dimensions $3,3,1$. These give the corresponding
lower bounds on arbitrary complete lists.
\end{proposition}
\begin{proof}
The unary, binary, and ternary records above respect all valid
lower-arity equations. The displayed exact identity words and equations
have records spanning the stated spaces. Apply
\hyperref[lem:geometric-obstruction]{Lemma~\ref*{lem:geometric-obstruction}}.
\end{proof}

\begin{samepage}
\begin{theorem}[Minimum ordered presentations]\label{thm:ordered-minima}
The ordered minima are ten and eight, with profiles $(1,3,4,2)$ and
$(1,3,3,1)$, respectively.
\end{theorem}
\begin{proof}
For ordered circuits, the scalar calculation and
Proposition~\ref{prop:geometric-lower} give the lower profiles
$(1,3,4,2)$ and $(1,3,3,1)$. The complete lists in
Proposition~\ref{prop:complete} attain each coordinate, proving the
ordered assertions.
\end{proof}
\end{samepage}

\section{Symmetric presentations and minimum counts}
\label{app:symmetric-minima}\label{sec:symmetric}

We now allow structural wire permutations, with the conventions of
Section~\ref{sec:syntax}. This reduces both minimum counts to seven.

\subsection{Seven-rule lists}\label{sec:blake-comparison}
The minimum symmetric lists are, respectively,
\[
\boxed{R1,R2,R3,R4,B_0,B_{\mathrm R},R_\ast},\qquad
\boxed{C1,C2,C3,C4,B_0,B_{\mathrm C},C14}.
\]
The scalar, unary, and ternary equations are those of
Figure~\ref{fig:ordered-rules}. Figure~\ref{fig:symmetric-binary} gives
the common binary equation $B_0$ and the family-specific equations
$B_{\mathrm R}$ and $B_{\mathrm C}$.
% BEGIN FIGURE SOURCE structural_swap_rules.tex
\begin{RuleFigure}
\centering
\begin{minipage}{\linewidth}
\small
\RuleRow{$B_0$}{
\begin{quantikz}[column sep=0.13cm,row sep={0.48cm,between origins},align equals at=1.5]
\qw & \gate{H} & \ctrl{1} & \gate{H} & \ctrl{1} & \gate{H} & \qw  \\
\qw & \gate{H} & \control{} & \gate{H} & \control{} & \gate{H} & \qw
\end{quantikz}\quad$=$\quad \begin{tikzpicture}[x=1cm,y=1cm,baseline=-0.5ex,line width=0.8pt]
% Structural SWAP crosses the wires; the following two dots are CZ.
\draw (0,0.24)--(0.17,0.24)--(0.65,-0.24)--(1.10,-0.24);
\draw (0,-0.24)--(0.17,-0.24)--(0.65,0.24)--(1.10,0.24);
\draw (0.92,-0.24)--(0.92,0.24);
\fill (0.92,0.24) circle (2pt);
\fill (0.92,-0.24) circle (2pt);
\end{tikzpicture}
}
\RuleRow{$B_{\mathrm R}$}{
\begin{quantikz}[column sep=0.13cm,row sep={0.48cm,between origins},align equals at=1.5]
\qw & \gate{H} & \ctrl{1} & \gate{H} & \ctrl{1} & \gate{H} & \ctrl{1} & \gate{H} & \ctrl{1} & \qw  \\
\qw & \qw & \control{} & \qw & \control{} & \qw & \control{} & \qw & \control{} & \qw
\end{quantikz}\quad$=$\quad \begin{quantikz}[column sep=0.13cm,row sep={0.48cm,between origins},align equals at=1.5]
\qw & \qw & \qw  \\
\qw & \gate{Z} & \qw
\end{quantikz}
}
\RuleRow{$B_{\mathrm C}$}{
\begin{quantikz}[column sep=0.13cm,row sep={0.48cm,between origins},align equals at=1.5]
\qw & \ctrl{1} & \gate{H} & \gate{S} & \gate{S} & \gate{S} & \ctrl{1} & \gate{H} & \ctrl{1} & \qw  \\
\qw & \control{} & \qw & \qw & \qw & \qw & \control{} & \qw & \control{} & \qw
\end{quantikz}\quad$=$\quad \begin{quantikz}[column sep=0.13cm,row sep={0.48cm,between origins},align equals at=1.5]
\qw & \gate{S} & \gate{H} & \gate{S} & \qw  \\
\qw & \gate{S} & \qw & \qw & \qw
\end{quantikz}\;$\omega^7$
}
\end{minipage}
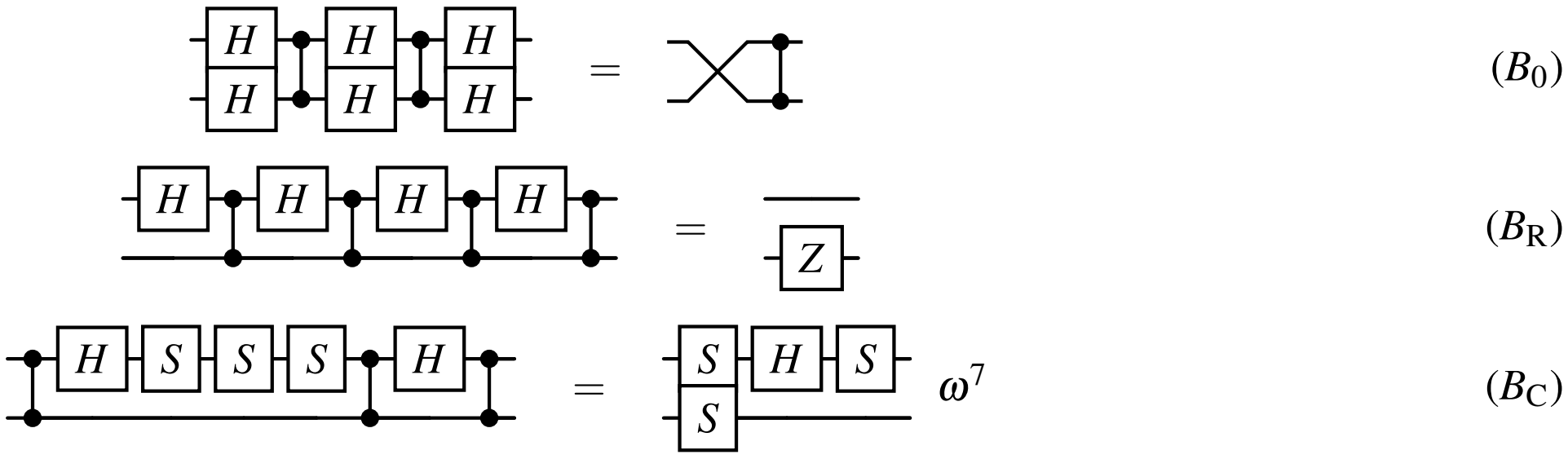
\caption{Binary equations for the symmetric presentations: $B_0$ is common to both families, with $B_{\mathrm R}$ for the real case and $B_{\mathrm C}$ for the complex case. The crossing denotes structural SWAP.}
\label{fig:symmetric-binary}
\end{RuleFigure}
% END FIGURE SOURCE structural_swap_rules.tex

\subsection{Soundness and completeness}
\label{app:symmetric-completeness}

\begin{proposition}\label{prop:symmetric-complete}\label{prop:seven-complete}
The two seven-rule lists are sound and complete at every wire count.
\end{proposition}
\begin{proof}
The retained equations are sound by Proposition~\ref{prop:soundness}.
Direct multiplication of the generator matrices verifies $B_0$,
$B_{\mathrm R}$, and $B_{\mathrm C}$, including the scalar factor
$\omega^7$ in $B_{\mathrm C}$.

Supplement~B, \emph{Blake's laws from seven symmetric Clifford equations}, derives all ten real
and all eight complex laws in Blake's symmetric presentations
\cite[Figures~2--3]{blake}. The scalar order and the two single-gate
unary orders are retained in each case; the other seven real and five
complex laws are explicitly derived. The proofs use only the respective
seven starting equations, previously established identities, and structural
wiring. The binary deductions establish CZ involutivity, its endpoint
symmetry, and phase transport; the retained ternary equation then
supplies the three-wire interaction law. No CZ symmetry or order law
is assumed. The target-law indexes on pages~4 and~25 of Supplement~B
link each law to its proof.

To compare signatures, use the arity-preserving dictionary
\begin{equation*}% check-id: eq:gate-substitution
\mathrm{CNOT}_{0\to1}=H_1CZ_{01}H_1,\qquad
CZ_{01}=H_1\mathrm{CNOT}_{0\to1}H_1.
\end{equation*}
The substitutions are inverse using $H^2=I$.
Every primitive CZ circuit can thus be written in the CNOT signature
and converted back. Substituting the Supplement~B derivations into
Blake's completeness theorem \cite[Theorem~22(1--2)]{blake} proves
symmetric completeness.
\end{proof}

\subsection{Geometric lower bounds}\label{sec:symmetric-geometry}
Write $A_n^{\mathrm{sym}}$ and $K_n^{\mathrm{sym}}$ for the relative
groups and kernels with structural wire permutations.
Let $h,s,z,c$ be total gate counts modulo two, and let $\tau$ count
adjacent structural crossings modulo two. Equivalently, erase the
primitive gates and take the parity of the remaining wire permutation.
On an equation, count both sides together. All scalars have weight zero.

Structural SWAP can move a single-qubit gate from one wire to the other:
$\sigma(Z\otimes I)=(I\otimes Z)\sigma$. The separate records on the two wires
therefore combine into total $Z$ parity in the real case and total
$H+S$ parity in the complex case. Ordinary $CZ$ parity is also preserved
by every unary and structural rewrite. It need not be even on an
identity: on two real wires both $CZ$ and SWAP have determinant $-1$.
This replaces the ordered binary half-count by $c$.

At arity three, every binary equation must also preserve the record.
The real binary determinant is $(-1)^{c+\tau}$. For complex circuits,
SWAP exchanges the wire patterns of the six odd forms and therefore
exchanges three pairs. Its contribution to their permutation sign is
also odd. Thus the symmetric records are
\noindent\begin{minipage}[t]{.48\linewidth}\centering\textbf{Real}
\begin{equation*}% check-id: eq:sym-geometric-real-binary
q^{\mathrm{sym}}_{\mathrm R,2}(w)=(c,z).
\end{equation*}
\begin{equation*}% check-id: eq:sym-geometric-real-ternary
q^{\mathrm{sym}}_{\mathrm R,3}(w)=c+\tau.
\end{equation*}
\end{minipage}\hfill\begin{minipage}[t]{.48\linewidth}\centering\textbf{Complex}
\begin{equation*}% check-id: eq:sym-geometric-complex-binary
q^{\mathrm{sym}}_{\mathrm C,2}(w)=(c,h+s).
\end{equation*}
\begin{equation*}% check-id: eq:sym-geometric-complex-ternary
q^{\mathrm{sym}}_{\mathrm C,3}(w)=h+s+c+\tau.
\end{equation*}
\end{minipage}

\begin{proposition}[Symmetric geometric lower bounds]\label{prop:lower}
The four maps above descend to the corresponding relative circuit
groups $A_n^{\mathrm{sym}}$. Their restrictions to $K_n^{\mathrm{sym}}$
are surjective onto $\Ftwo^2$ at arity two and $\Ftwo$ at
arity three, for both real and complex circuits. Hence every complete
symmetric presentation requires at least two binary equations and one
ternary equation.
\end{proposition}
\begin{proof}
The single-qubit axis signs preserve every unary equation, and the two binary
semantic signs preserve every binary equation. Structural wire
permutations preserve total gate counts and crossing parity. Hence the
four maps are additive and conjugation invariant. Their binary witnesses are
\begin{center}
\begin{tabular}{@{}lll@{}}\toprule
Theory & Common equation & Family equation\\\midrule
Real & $q(B_0)=(1,0)$ & $q(B_{\mathrm R})=(0,1)$\\
Complex & $q(B_0)=(1,0)$ & $q(B_{\mathrm C})=(1,1)$\\\bottomrule
\end{tabular}
\end{center}
Both pairs span $\Ftwo^2$. At ternary arity $R_\ast$ and $C14$ have
record one. Lemma~\ref{lem:geometric-obstruction} gives the bounds.
Appendix~\ref{app:symmetric-checks} verifies the records and their
compatibility with the structural laws in detail.
\end{proof}

\subsection{Arity-wise sharpness}\label{app:symmetric-additivity}
\begin{theorem}[Minimum symmetric presentations]\label{thm:symmetric}
In the symmetric setting, both signatures have minimum seven, with
profile $(1,3,2,1)$. These minima hold in positive circuit syntax,
without formal inverse symbols, and under the arity-preserving CZ/CNOT
substitutions on
the corresponding CNOT signatures.
\end{theorem}
\begin{proof}
The scalar and unary problems are unchanged: there are no nontrivial
wire permutations below two wires. Their bounds $1,3$, together with
Proposition~\ref{prop:lower}, give $1+3+2+1=7$. The complete lists in
Proposition~\ref{prop:seven-complete} attain every coordinate.
The positive-syntax and CNOT comparisons are justified in
Appendix~\ref{app:symmetric-checks}.
\end{proof}

\section{Constructing presentations from free kernels}\label{sec:models}
For ordered wires, the finite-graph construction helped us choose sufficient
equations and organize completeness derivations. Let $B,D$ be the exact one- and two-qubit
groups, and $C$ their common scalar subgroup. Superscripts specify the
wires on which each group acts. Set
$V=B^{(0)}B^{(1)}$, $P=D^{(01)}B^{(2)}$,
$Q=B^{(0)}D^{(12)}$, and $L=B^{(0)}B^{(1)}B^{(2)}$.
The relative presentations are
\[
 A_1\cong C\times F(a,b),\qquad
 A_2\cong\langle V,t\mid tct^{-1}=c\ (c\in C)\rangle,\qquad
 A_3\cong P*_LQ,
\]
where $(a,b)=(H,Z)$ or $(H,S)$ and $t=CZ_{01}$.
The binary presentation is an HNN extension over $C$; modulo scalars
it is $(V/C)*\mathbb Z$. Proposition~\ref{prop:models} in
Appendix~\ref{app:kernel} proves these identifications and $P\cap Q=L$.

Bass--Serre theory \cite{serreTrees} supplies a tree $\mathcal T_n$ at
each of these arities. A kernel element fixing a vertex lies in a
conjugate of a block on which evaluation is injective. Since it evaluates
to the identity, it must itself be the identity. Thus $K_n$ acts freely.
The quotient graph
$\Gamma_n=K_n\backslash\mathcal T_n$ is finite because $G_n$ is finite,
and $K_n\cong\pi_1(\Gamma_n)$. A spanning tree gives a free basis of
loops, one per remaining edge. Candidate equations suffice exactly when
their contextual applications kill every basis loop. Expressing these
loops as products of conjugates yields circuit derivations.

The graph basis generates $K_n$ freely; the counted equations need only
generate it normally under all circuit contexts. This distinction
allows much smaller lists. The construction supplies finitely many
targets, although it does not guarantee termination of a search for
their deductions.

\section{Conclusion and further directions}\label{sec:conclusion}
The four presentations attain arity-wise geometric lower bounds.
Explicit circuit derivations prove completeness; the free-kernel
construction supplies finite targets for finding sufficient equations.
When do context-invariant abelian quotients give sharp bounds, and when
are noncommutative obstructions needed? Ancillary preparation or elimination
would require a different filtration, since they can decrease width.

\label{qpl:main-end}
\clearpage
\paragraph{Acknowledgments.}
The author thanks Peter Selinger for the observation that the unary
mod-two records can be understood through a coloring of the sphere.
This perspective motivated the geometric presentation of the lower bounds.

\begingroup
\setlength{\parskip}{0pt}

\endgroup

\clearpage
\appendix
\section{Equational consequence and the filtration proof}\label{app:filtration}
\begin{proposition}[Equation--normal-closure correspondence]
\label{prop:normal}
Let $S_n(\mathcal R)$ be all arity-$n$ relators obtained by legal tensor placements of equations in $\mathcal R$. Then
\[
C\equiv_{\mathcal R}D
\quad\Longleftrightarrow\quad
CD^{-1}\in\Ncl_{F_n}\bigl(S_n(\mathcal R)\bigr).
\]
\end{proposition}
\begin{proof}
Each elementary replacement contributes a conjugate of a placed relator or its inverse. A finite derivation therefore gives a product of such conjugates. Conversely, such a product can be read as a sequence of contextual equation applications. Every equation may be used in either direction, and taking inverses of both sides preserves derivability.
\end{proof}

\begin{proof}[Full proof of Theorem~\ref{thm:arity-filtration}]

A derivation at width $n$ uses only equations of displayed arity
at most $n$. In $A_n$, every smaller-arity equation vanishes. The
normal-closure correspondence therefore implies that the arity-$n$
equations of any complete list normally generate $K_n$: each contributes
one relator and its ambient conjugates. Hence every complete list has
at least $\nu_n$ equations of that arity. Apply this also to $\mathcal T$. In particular these kernels are finitely normally
generated. If $n>m$, every equation of $\mathcal T$ has smaller arity;
its placements already vanish in $A_n$. Completeness of $\mathcal T$
then gives $K_n=\{e\}$.

For the upper bound, at each arity choose a minimum normal generating
set of $K_n$ in $A_n$ and represent each generator by a circuit word
$w\in F_n$. Since its image in $A_n$ lies in $K_n$, the word $w$
evaluates to the identity, so $w=I$ is a sound equation. Impose
these equations in increasing arity. Inductively, suppose all equalities
below $n$ are derivable. The normal closure of the equations imposed at earlier stages,
placed on $n$ wires, is exactly $N_{<n}$. Every such equation is sound,
so its placed relator lies in $N_{<n}$. Conversely, the induction
hypothesis derives every sound equation on fewer wires, so every
generator of $N_{<n}$ is already available. The current arity-$n$
quotient is consequently $A_n$. The chosen normal generators identify
exactly the elements of $K_n$ with the identity. Thus two $n$-wire
circuits become equal exactly when they represent the same operator.

After arity $m$, every equation of $\mathcal T$ is derivable at its own
displayed arity. Replacing each use of such an equation by its derivation
transfers every $\mathcal T$-derivation to the chosen family, proving
completeness at every wire count. The arity-wise lower bounds apply to every
competing family, including families containing higher-arity equations,
and sum to the claimed minimum.
\end{proof}

\section{Verification of the binary records}\label{app:binary}
For an identity word $w\in K_2$, count gate exponents with each
formal inverse contributing $-1$, as in Section~\ref{sec:binary-geometry}.
Let $h_j,z_j,s_j$ denote the exponents of $H_j,Z_j,S_j$, and $c$ that
of $CZ$. The binary characters come from single-qubit axis permutations and
an additional determinant-based sign.

On the Pauli $X,Z$ plane of each wire, consider the coordinate
lines and the diagonal lines through $X+Z$ and $X-Z$. Lines are
unoriented: reversing a direction does not change its line. The gate
$H$ exchanges the coordinate lines and fixes each diagonal line;
in particular, it sends $X-Z$ to its negative. The gate $Z$ fixes each
coordinate line and exchanges the diagonals. Their two permutation
signs therefore count $H$ and $Z$ modulo two. Equal unary operators
induce the same permutations, so every valid unary equation preserves
these bits. In a two-wire word, they count only the single-qubit
gates; $CZ$ contributes zero. This describes the gate counts, not
the action of $CZ$ on single-qubit Pauli operators.

On two wires the determinants of $H_j,Z_j$ and $-I_4$ are $+1$,
whereas $\det(CZ)=-1$. Hence $c$ is even on $K_2$. No lower-arity
equation changes the signed $CZ$ exponent, so $c:A_2\to\mathbb Z$
is a homomorphism. Its half, restricted to the kernel and reduced
modulo two, is additive and invariant under conjugation.

The real lower panel of Figure~\ref{fig:geometric-binary} tracks the
determinant sign of the evaluated circuit as gates are appended. Single-qubit
gates leave it unchanged; each $CZ$ or $CZ^{-1}$ reverses it. An identity
word returns to $+1$, while its signed half-count can still be odd.
For example, $CZ^2=I$ traces $+\to-\to+$ and has $c/2=1\pmod2$.
The cancellation $CZCZ^{-1}$ has signed count zero. This distinction
is retained in $A_2$ until a binary equation is imposed.

The $H$-parities on the two wires agree on an exact identity word. To see this,
let $m$ be the number of Hadamard occurrences, counting inverse
occurrences positively as well. Each contributes $1/\sqrt2$ times
an integer matrix; all other real generators and their inverses have
integer matrices. The evaluated word is therefore $2^{-m/2}M$ with
$M$ integral. If it equals $I$, then $M=2^{m/2}I$, which forces $m$
even. Modulo two, signed and unsigned counts agree, giving
$h_0+h_1=0$ and hence $h_0=h_1$. Only one of these two bits is needed.
Together with the two $Z$-parities and the determinant half-count,
this gives
the real binary record $q_{\mathrm R,2}$ defined in Section~\ref{sec:binary-geometry}.
The exact displayed equations have records
\[
 q_{\mathrm R,2}(R5)=1000,\quad q_{\mathrm R,2}(R10)=0100,\quad
 q_{\mathrm R,2}(R11)=0010,\quad q_{\mathrm R,2}(R12)=0001.
\]
These are the four coordinate vectors, so the record is surjective.
For example, $R10$ has two $CZ$ gates on each side, but its right side
has one additional $Z_1$: it changes only the second coordinate.

For complex circuits, use the three unoriented Pauli-axis lines.
$H$ exchanges $X$ and $Z$, whereas $S$ exchanges $X$ and $Y$.
Each gate contributes one exchange, so the permutation parity on wire
$j$ is $h_j+s_j$. Equal unary operators induce the same permutation,
which proves that every valid unary equation preserves this sum.
The separate counts need not be preserved: $(HS)^3=\omega I$ changes
both $H$ and $S$ parity, but preserves their sum.

For the additional bit, construct a multiplicative quantity $\Delta$
on $A_2$, before binary equations are imposed. Retain the one-qubit
determinant before it is squared by tensoring with an identity wire. Define
$\Delta(U\otimes V)=\det(U)\det(V)$ on tensor products of
single-qubit operators. Moving a
scalar $\alpha$ between the factors multiplies one determinant by
$\alpha^2$ and the other by $\alpha^{-2}$, so the definition is
independent of the factorization. It satisfies
$\Delta(U\otimes V)^2=\det(U\otimes V)$.
To retain this property for $CZ$, whose determinant is $-1$, choose
$\Delta(CZ)=i$. The resulting assignments are
\[
 \Delta(\omega)=i,\quad \Delta(H_j)=-1,\quad
 \Delta(S_j)=i,\quad \Delta(CZ)=i.
\]
Here $\Delta$ multiplies under composition. For any unary expression
$u$ with signed counts $h,s,\phi$, its actual one-qubit determinant is
$\det(u)=i^{2h+s+\phi}$. Thus every valid unary equation preserves
$\Delta$, not only the three retained unary equations. Scalar relations
and spatial interchange also preserve it. Consequently it is defined
on $A_2$ and satisfies
\[
 \Delta(w)^2=\det(\pi_2(w)).
\]
For an exact identity word $w\in K_2$, this forces
$\Delta(w)\in\{+1,-1\}$. Encode these two values by $0,1$, respectively.
Multiplication of signs becomes addition of bits, and conjugation
does not change the bit. For example,
$1\xrightarrow{CZ}i\xrightarrow{CZ}-1$ gives a nonzero record for
$CZ^2=I$. Thus $\Delta$ distinguishes $CZ^2$ from the empty identity
circuit in $A_2$, although they have the same matrix.

Let $\phi$ be the signed scalar $\omega$ exponent of a complex kernel
word. Combining the sign of $\Delta$ with the axis-permutation signs
on the two wires gives
the complex binary record $q_{\mathrm C,2}$ defined in Section~\ref{sec:binary-geometry}.
If $N$ denotes the numerator in the first coordinate, then
$\Delta(w)=i^N=(-1)^{N/2}$ on $K_2$. Thus $N/2\pmod2$ is precisely
the bit encoding the sign of $\Delta$; it is not $\Delta$ itself.
Changing $\phi$ by eight has no effect, whereas omitting a scalar
correction can change the record. The exact identities, with their displayed scalar factors, give
\[
 q_{\mathrm C,2}(C5)=100,\qquad q_{\mathrm C,2}(C10)=001,
 \qquad q_{\mathrm C,2}(C11)=010.
\]
Thus three binary records are independent. In $C10$, the left side
has one $H_0$ and two $CZ$ gates. The right has two $H_0$, three $S_0$,
one $S_1$, one $CZ$, and the scalar $\omega^{-1}$. The first-wire
$H+S$ counts are both odd; only the second-wire parity changes.
Moreover, $\Delta$ is $i(-1)i=1$ on the left and
$i^{-1}(-1)^2i^4i=1$ on the right. This gives the stated record $001$,
including its zero first coordinate and its exact phase.

\section{The six odd quadratic forms}\label{app:forms}
For complex circuits, the relevant sign comes from a permutation of
six colorings of the two-qubit Pauli labels. A label
$(x,z)\in\Ftwo^2\oplus\Ftwo^2$ represents $X^xZ^z$ modulo scalar.
The commutation pairing is
\[
 [(x,z),(x',z')]=x\cdot z'+z\cdot x':
 \quad 0\text{ means commuting},\quad 1\text{ means anticommuting}.
\]
Clifford conjugation preserves this pairing. A \emph{quadratic
refinement} assigns a color $q(v)\in\Ftwo$ to each label, with
\[
 q(0)=0,\qquad q(v+w)=q(v)+q(w)+[v,w].
\]
Thus colors add for commuting Paulis, with an extra $1$ for
anticommuting Paulis. Let $g_U$ be the permutation of Pauli labels
induced by Clifford conjugation with $U$. It acts on colorings by
$(U\cdot q)(v)=q(g_U^{-1}(v))$. Since $g_U$ preserves the commutation
pairing, this action preserves the refinement condition.

The six refinements we use can be constructed from one-qubit colorings.
Since $X,Z$ anticommute and their product has label $Y$, a one-qubit
coloring satisfies $q(X)+q(Y)+q(Z)=1$. Its four possibilities are
\begin{center}
\begin{tabular}{@{}lcccc@{}}\toprule
Marked labels & $I$ & $X$ & $Y$ & $Z$\\\midrule
$X$ & 0 & 1 & 0 & 0\\
$Y$ & 0 & 0 & 1 & 0\\
$Z$ & 0 & 0 & 0 & 1\\
$X,Y,Z$ & 0 & 1 & 1 & 1\\\bottomrule
\end{tabular}
\end{center}
Here marked means color $1$. Every two-qubit refinement is obtained
from two such colorings by
$q(v_0\oplus v_1)=q_0(v_0)+q_1(v_1)$, where $v_i$ is a Pauli label
on wire $i$: labels on different wires commute.
There are therefore sixteen refinements. Exactly six use the
all-marked pattern on one wire and a single-marked pattern on the
other: two choices of wire and three choices of marked Pauli.
Each has $1\cdot3+3\cdot1=6$ zero-colored labels; the other ten have
ten zeros. The number of zeros is preserved by a permutation of Pauli
labels, so Cliffords permute these six refinements among themselves.
These are the \emph{odd} quadratic refinements, given explicitly by
\[
 q_{a,b}(x,z)=x\cdot z+a\cdot x+b\cdot z,\qquad a\cdot b=1.
\]
Here $a_i=q(X_i)$ and $b_i=q(Z_i)$ are the markings of the single-qubit
$X,Z$ labels. Scalars and Pauli operators act trivially on labels
modulo phase. The sign of the action on these six refinements
multiplies under composition, giving a sign character of the exact
two-qubit Clifford group. Label the forms by
\[
 (a,b)=(1,1),(1,3),(2,2),(2,3),(3,1),(3,2),
\]
where integers denote two-bit vectors with wire $0$ the low bit.
Their one-qubit marking patterns, in this order, are
\begin{center}
\begin{tabular}{@{}lcccccc@{}}\toprule
Form & 1 & 2 & 3 & 4 & 5 & 6\\\midrule
Wire $0$ & all & all & $Y$ & $Z$ & all & $X$\\
Wire $1$ & $Y$ & $Z$ & all & all & $X$ & all\\\bottomrule
\end{tabular}
\end{center}
Here all means $X,Y,Z$ are marked. For instance, $H_0$ exchanges
forms 4 and 6 by exchanging the $X,Z$ lines on wire $0$; an
all-marked pattern is unchanged. Substitution in $q_{a,b}$ gives
\begin{center}
\begin{tabular}{@{}ccccc@{}}\toprule
$H_0$ & $H_1$ & $S_0$ & $S_1$ & $CZ$\\\midrule
$(4\ 6)$ & $(2\ 5)$ & $(3\ 6)$ & $(1\ 5)$ & $(1\ 5)(2\ 4)(3\ 6)$\\\bottomrule
\end{tabular}
\end{center}
Indeed, $H_i$ exchanges $a_i,b_i$; $S_i$ replaces $a_i$ by
$a_i+b_i+1$; and $CZ$ adds $(b_1,b_0)$ to $a$. Concretely, $CZ$ fixes $Z_0,Z_1$
and exchanges $X_0$ with $X_0Z_1$ and $X_1$ with $Z_0X_1$.
For form 1, this changes the colors of $(X_0,Z_0;X_1,Z_1)$ from
$(1,1;0,0)$ to $(1,1;1,0)$, giving form 5. The other two exchanges
follow in the same way. Each $H$ or $S$ exchanges one pair of forms;
$CZ$ exchanges three pairs. All five permutations are therefore odd.
Their sign on any two-wire circuit is encoded by
the count $\lambda=\#H+\#S+\#CZ\pmod2$,
with scalar weight zero. A valid one-wire equation has
the same property when placed beside an unchanged wire.
Every binary rewrite placed on three wires consequently preserves
$\lambda$: the surrounding gates have unchanged contributions.
The same holds for the structural laws. Hence $\lambda$ is defined
on $A_3$ and is context invariant. The exact word
\[
 C14:\quad(CZ_{12}H_0H_1CZ_{01}H_0H_1CZ_{01})^3=I
\]
contains twelve Hadamards and nine $CZ$ gates, so its record is one.
The empty identity circuit has record zero: $\lambda$ distinguishes
these identity words before ternary equations are imposed. It is
therefore surjective on $K_3$, forcing at least one ternary equation.

On real kernel words, total $H$ parity is even by the integer-matrix
argument in Section~\ref{sec:binary-geometry}. With $Z=S^2$, the complex record restricts to the sum of
the two real block signs. This connects the two constructions without
identifying their different kernels.

\section{Verification for structural wire permutations}\label{app:symmetric-checks}
The six quadratic forms are numbered as in Appendix~\ref{app:forms}.
\begin{proof}[Full proof of Proposition~\ref{prop:lower}]
\emph{Binary records.}
No unary equation contains $CZ$, so it preserves $c$. The single-qubit axis
arguments in Section~\ref{sec:binary-geometry} show that every valid
unary equation also preserves total $Z$ parity in the real case and
total $H+S$ parity in the complex case. The gates $CZ$ and structural
SWAP do not contribute to this gate-count coordinate. Scalars have
weight zero in both coordinates.

\emph{Ternary records.}
Every valid binary equation is now available, so the new records must
also survive those rewrites. On two real wires, all single-qubit operators and scalars have determinant
$+1$, whereas both $CZ$ and SWAP have determinant $-1$. Indeed,
$\det(U\otimes I_2)=\det(U)^2=1$, and SWAP exchanges $|01\rangle$
with $|10\rangle$. Therefore $c+\tau$ is the bit recording the sign of the two-qubit
determinant. Every valid binary equation preserves
it, including when transported to another pair of wires.

For complex circuits, use the sign of the permutation of the six odd
quadratic forms in Section~\ref{sec:ternary-geometry}. All five gate
placements listed there are odd. In the same labeling, SWAP acts as
\begin{equation*}% check-id: eq:sym-swap-forms
(1\ 3)(2\ 4)(5\ 6),
\end{equation*}
which is also odd. In the marking table, it simply exchanges the two wire
patterns: $(\mathrm{all},Y)$ with $(Y,\mathrm{all})$, and likewise
for $Z$ and $X$. Thus SWAP contributes one to the same permutation
parity as $H,S,CZ$, giving $h+s+c+\tau$ on the exact two-wire
Clifford group. Every valid binary equation preserves this sign.
For both theories, this also covers unary equations placed beside
an unchanged wire.

Finally, moving gates along structural wire permutations, or
exchanging gates on disjoint wires, changes their positions or order
but preserves their total counts. Erasing the primitive gates on each side of any
structural wiring identity gives the same permutation, so $\tau$ is
also unchanged. Scalar movement and inverse cancellation preserve
the stated weights. Together with the lower-arity checks above, these
observations show that each record is well defined on the group
obtained after imposing the smaller-arity equations and structural
wiring laws. Joining words adds records, so these maps are
homomorphisms. Hence they are invariant under conjugation.

\begin{samepage}
\emph{Surjectivity on the kernels.}
The exact relators of $B_0$, $B_{\mathrm R}$, and $B_{\mathrm C}$
in Figure~\ref{fig:symmetric-binary} have the following values:
\begin{center}
\begin{tabular}{@{}lll@{}}\toprule
Theory & Common equation & Family equation\\\midrule
Real & $q(B_0)=(1,0)$ & $q(B_{\mathrm R})=(0,1)$\\
Complex & $q(B_0)=(1,0)$ & $q(B_{\mathrm C})=(1,1)$\\\bottomrule
\end{tabular}
\end{center}
\end{samepage}
The real equation $B_{\mathrm R}$ has four $CZ$ gates on the left and one $Z$ on the
right. In $B_{\mathrm C}$ the $CZ$ counts are three and zero, while
the $H+S$ counts are five and four. These counts give the displayed
records. Both pairs span $\Ftwo^2$: in the complex case, adding
$(1,0)$ and $(1,1)$ gives $(0,1)$. The exact relator of the complex
equation includes its scalar factor $\omega^7$, which has weight zero.
At arity three, the exact equations $R_\ast$ and $C14$ give
\begin{equation*}% check-id: eq:sym-ternary-values
q^{\mathrm{sym}}_{\mathrm R,3}(R_\ast)=1,\qquad
q^{\mathrm{sym}}_{\mathrm C,3}(C14)=1.
\end{equation*}
For $R_\ast$, the two ordered $CZ$ parities are $(0,1)$; for $C14$ there
are twelve Hadamards and nine $CZ$ gates. Neither word contains a
structural swap. Their exact soundness was established in Propositions~\ref{prop:soundness} and~\ref{prop:symmetric-complete}. Thus all four kernel maps are
surjective. The lower bounds follow
from \hyperref[lem:geometric-obstruction]{Lemma~\ref*{lem:geometric-obstruction}}.
\end{proof}
We now justify the positive-syntax and CNOT clauses of
Theorem~\ref{thm:symmetric}.

\begin{proof}[Positive syntax and the CNOT signature]
A complete positive presentation remains complete after formal
inverses are adjoined. For each primitive gate $g$, choose a positive
circuit $u$ representing its semantic inverse. The positive equalities
$gu=ug=I$ follow by completeness, and hence $g^{-1}=u$ in the groupoid.
Replacing inverses by these words reduces every groupoid equality to
a positive one. A smaller positive presentation would therefore
contradict the groupoid lower bound. The seven-equation lists are already
complete in positive syntax by Supplement~B. The same argument, with the
positive derivations of Supplement~A, gives the ordered minima in positive syntax.
For the CNOT comparison, any complete competing presentation derives
$H^2=I$, so the CZ/CNOT substitutions are inverse in its presented theory
without adding a counted equation. They preserve arities and equation
counts, so the same minimum holds with CNOT in place of CZ.
\end{proof}

\section{Relative presentations and free kernels}
\label{app:kernel}

We now turn the arity filtration into a method for finding complete
equation lists on ordered wires. At wire count $n$, all identities on
fewer wires have already been imposed. We describe the resulting group
$A_n$, then construct a finite set of identity words whose derivations
would establish completeness at that wire count. Bass--Serre theory
provides the trees used in this construction.

Write $C=C_2$ in the real case and $C=C_8$ in the complex case. Let
$B$ and $D$ be the groups of one- and two-qubit operators generated by
the chosen gates, retaining scalar phases. A superscript specifies
which wires an operator acts on.

\begin{proposition}[The relative presentations]
\label{prop:models}
For either theory,
\[
A_0\cong\mathbb Z,\qquad A_1\cong C\times F(a,b),
\]
where $(a,b)=(H,Z)$ or $(H,S)$. At arity two, set
$V=B^{(0)}B^{(1)}$, the group of independent one-qubit operations
on wires $0$ and $1$. Then
\[
A_2\cong\langle V,t\mid tct^{-1}=c\ (c\in C)\rangle,
\qquad t=CZ_{01}.
\]
At arity three, set
\[
P=D^{(01)}B^{(2)},\qquad Q=B^{(0)}D^{(12)},\qquad
L=B^{(0)}B^{(1)}B^{(2)}.
\]
Here $P$ permits a two-qubit operation on wires $0,1$ and an independent
operation on wire $2$; $Q$ permits an operation on wire $0$ and a
two-qubit operation on wires $1,2$. The group $L$ consists of independent
one-qubit operations on all three wires. These are subgroups of actual
three-qubit operators, including scalar phases. They satisfy $P\cap Q=L$, and
\[
A_3\cong P\ast_L Q.
\]
In each presentation, evaluation sends the indicated circuit blocks
and primitive gates to their exact operators.
\end{proposition}
\begin{proof}
Before the scalar-order equation is imposed, every scalar word is an
integer power of the scalar generator. Composition adds exponents,
giving $A_0\cong\mathbb Z$. Imposing its order equation gives $C$.
Scalars commute with every gate by the spatial law, while no unary
equations have yet been imposed between $H$ and $Z$, or between $H$
and $S$. This gives $A_1\cong C\times F(a,b)$.

At arity two, all one-wire identities and the commutation of gates on
disjoint wires have been imposed. An element of $V$ is $u\otimes v$,
with $u,v\in B$. Multiplying $u$ by a scalar $c\in C$ and $v$ by
$c^{-1}$ leaves this operator unchanged. These are exactly the
identifications between the two commuting copies of $B$: the kernel
of $(u,v)\mapsto u\otimes v$ consists of pairs $(c,c^{-1})$, since
$u\otimes v=I$ forces both factors to be reciprocal scalar matrices.
This construction is the central product over $C$.

The complete one-wire theory determines all products within $V$.
We now adjoin the symbol $t=CZ_{01}$. It overlaps both wires, and
no smaller-arity equation contains it. The only additional defining
equations involving $t$ require it to commute with scalars. This is
the displayed presentation of $A_2$, a Higman--Neumann--Neumann (HNN)
extension of $V$ over $C$ with the identity map on $C$. Removing the
common scalar subgroup gives the free product
$A_2/C\cong(V/C)*\mathbb Z$. The infinite cyclic factor is generated
by the image of $t$; in particular, $t^2=e$ has not yet been imposed.

At arity three, the complete two-wire theory, together with independent
one-qubit operations on the remaining wire, determines all products
within $P$ and $Q$. Every primitive gate placement belongs to one of
these blocks, so every circuit word can be written as a product of
blocks from $P$ and $Q$. Their common subgroup $L$ consists of tensor
products of single-qubit operators in $B$.

All structural commuting pairs occur within one of the two blocks:
$CZ_{01}$ commutes with the operators on wire~2 inside $P$, and
$CZ_{12}$ commutes with those on wire~0 inside $Q$. The two $CZ$
placements overlap and have no structural commutation. Every sound
equation on fewer than three wires also lies in one block. Thus the
lower-arity equations give all products within each block and identify
the two descriptions of every element of $L$. These are precisely the
identifications defining the amalgamated free product $P\ast_LQ$.
Replacing primitive gates by their block entries, or expanding those
entries back into circuits, respects these relations. Both translations
send each primitive placement to itself, so they undo one another.

To show that the operator groups $P$ and $Q$ intersect exactly in $L$,
suppose an operator factors across both cuts $01|2$ and $0|12$, so
\[
U=A_{01}\otimes B_2=C_0\otimes D_{12}.
\]
Since $B_2\ne0$, choose a linear functional $\ell$ on the last
single-qubit matrix space with $\ell(B_2)=1$. Applying
$\id\otimes\id\otimes\ell$ gives
$A_{01}=C_0\otimes E_1$, where
$E_1=(\id\otimes\ell)(D_{12})$. Hence
$U=C_0\otimes E_1\otimes B_2$ is a tensor product of three
single-qubit operators. If this operator is Clifford, conjugation of
each single-qubit Pauli shows that every tensor factor is Clifford
up to a scalar. The one-qubit generators realize all such Pauli
actions, as described in Appendix~\ref{app:unary}. Choose
$b_0,b_1,b_2\in B$ with the same single-qubit Pauli actions as these
factors; in the real case choose real orthogonal representatives.
Put $W=b_0\otimes b_1\otimes b_2$, which lies in $L$. Then
$W^{-1}U$ commutes with every Pauli operator, so it is scalar. Since
it belongs to $G_3$, this scalar lies in $C$. Therefore $U\in L$,
proving $P\cap Q=L$. The reverse containment is immediate.
Evaluation is injective on each block: distinct elements of a block
represent distinct operators.
\end{proof}

\subsection{Finite generators for the missing identities}
Bass--Serre theory associates a tree $\mathcal T_n$ to each of these
presentations \cite{serreTrees}. At unary arity, removing the common
scalar subgroup gives the Cayley tree of $F(a,b)$. At binary arity,
the vertices are cosets $aV$: words $a$ and $b$ label the same vertex
exactly when $a^{-1}b\in V$. Thus a vertex records a word up to right
multiplication by an already understood block. The oriented edges are
cosets $aC$, with $aC$ joining $aV$ to $atV$. An edge records a use
of $t$; scalars may move past $t$, which accounts for the identification
by $C$. This is the HNN tree. At ternary arity, the tree has vertices
$aP$ and $aQ$, with an edge $aL$ joining $aP$ to $aQ$.

No nonidentity element of $K_n$ fixes a vertex. For the binary tree,
the vertex group is $V$; for the ternary tree, it is $P$ or $Q$.
Write this group as $M$. If $k\in K_n$ fixes a vertex $aM$, then
$a^{-1}ka\in M$. Evaluation sends this element to the identity and
is injective on $M$. Thus $a^{-1}ka=e$ and $k=e$. In the unary
case, the kernel embeds after scalar removal and acts freely by
translations on the Cayley tree. These actions also never exchange
the endpoints of an edge while leaving that edge fixed: they preserve
edge orientations in the unary and binary trees and vertex types in
the ternary tree. In the terminology of tree actions, there are no
edge inversions.

Identify vertices and edges of $\mathcal T_n$ that differ by the action
of an element of $K_n$. This gives the quotient graph
$\Gamma_n=K_n\backslash\mathcal T_n$. Its vertices and edges can
be indexed using the actual operator groups: at binary arity they are
$G_2/V$ and $G_2/C$; at ternary arity they are
$G_3/P\sqcup G_3/Q$ and $G_3/L$. These sets are finite because the
Clifford groups are finite, and the unary quotient graph is finite
for the same reason. Since $K_n$ acts freely on the tree,
\[
K_n\cong\pi_1(\Gamma_n).
\]
Here $\pi_1(\Gamma_n)$ is the group of closed walks based at a fixed
vertex, with immediate backtracking cancelled.

Fix a base vertex and choose a spanning tree in $\Gamma_n$. Choose
one orientation for each edge outside the tree. Each such edge supplies
a based loop: follow the tree from the base vertex to its initial
vertex, traverse the edge, and return along the tree. These loops form
a free basis of $K_n$. Every loop is a product of them and their
inverses, by inserting the tree paths between its successive non-tree
edges. Once completeness has been established at smaller arities, a
proposed relation list is complete at arity $n$ if contextual
applications of its equations make all these finitely many loops trivial.

The basis loops generate every kernel word using products and inverses.
Circuit equations can also be applied inside arbitrary circuit contexts,
corresponding to conjugation by elements of $A_n$. Allowing these
contextual applications can make a smaller equation list sufficient.
This is why equations need only normally generate $K_n$ in $A_n$,
rather than supply a free basis of $K_n$.

For example, the binary edges indexed by $C$ and $CZ_{01}C$ give
the loop $V\to CZ_{01}V\to V$. These are two distinct directed
edges, not an edge followed by its reverse. Their loop represents the
kernel element $CZ^2$; deriving $CZ^2=I$ makes that element trivial. The unary colored graphs give the same
construction in its simplest form.

For each basis loop, seek a derivation of its circuit word equal to $I$
using the proposed equations. Deriving all these finitely many identities
proves completeness. Algebraically, each derivation expresses a kernel
generator as a product of conjugates of the proposed relators, so the
task is a finite list of normal-closure membership problems. The
reduction supplies finite targets; it does not guarantee that a search
for these expressions terminates.

\section{An alternative unary proof using colored spheres}\label{app:unary}
Colored sphere fillings give an alternative proof of the unary lower
bounds in Section~\ref{sec:unary-records} and also prove unary
completeness. Their records count face colors rather than gate exponents.
\begin{lemma}[Removing a common scalar subgroup]
\label{lem:scalars}
Let $\pi:A\twoheadrightarrow G$ restrict to an isomorphism from a central subgroup $C_A\le A$ onto a central subgroup $C_G\le G$. The quotient map induces an isomorphism
\[
\ker\pi\ \cong\ \ker(A/C_A\longrightarrow G/C_G).
\]
Under this correspondence, conjugating by $a\in A$ agrees with
conjugating by its coset $aC_A$.
\end{lemma}
\begin{proof}
The map on kernels is injective because $\ker\pi\cap C_A=\{e\}$. If $aC_A$ maps to the identity in $G/C_G$, choose the unique $c\in C_A$ with $\pi(c)=\pi(a)$. Then $ac^{-1}\in\ker\pi$ maps to $aC_A$. Centrality gives compatibility with conjugation.
\end{proof}
After the scalar-order equation is imposed, distinct elements of $C$
represent distinct scalar matrices. Sound equations cannot identify
them, so evaluation remains injective on $C$ at every arity.
We may therefore apply
\hyperref[lem:scalars]{Lemma~\ref*{lem:scalars}} to the relative groups below.

\begin{lemma}[Colored faces on a sphere]\label{lem:colored-sphere}
Let a connected graph divide a sphere into disk-shaped faces, colored
with $d$ colors, each used a positive even number of times. Fill a closed
edge-walk with faces, counting modulo two, and record the parity of each
color count. The record is independent of the filling and unchanged by
immediate backtracking. Joining walks adds their records; color-preserving
symmetries of the drawing preserve them. Walks from any fixed vertex
attain every vector in $\Ftwo^d$.
\end{lemma}

\begin{proof}

For a closed edge-walk, retain precisely the edges traversed an odd
number of times. At every vertex an even number of retained edge ends
meet, so these edges split into simple closed curves. Each curve bounds
a region on the sphere. Select the faces in one such region for each
curve, keeping a face only if it is selected an odd number of times.
Their boundary is exactly the retained edges, giving a filling.

If two fillings have this boundary, consider the faces selected in
exactly one of them. This set has no boundary: across an edge, either
both adjacent faces are selected or neither is. All faces are connected through adjacent faces, so the set is empty
or contains every face. The even color totals therefore make the record independent
of the filling.

Joining walks combines their fillings modulo two, so their color
counts add. Backtracking
contributes an edge twice. A color-preserving symmetry carries a filling to one with the same
record. To move a loop to a chosen starting vertex, add a path to
it and back. Each path edge is counted twice, leaving the record unchanged. For each color, walk from the fixed vertex to one face, around its
boundary and back. The record has $1$ in that color's coordinate and
zeros elsewhere. Joining these walks
produces every vector in $\Ftwo^d$.
\end{proof}

\begin{RuleFigure}
\centering\FigureTop{fig:geometric-unary}
\begin{tikzpicture}[x=1cm,y=1cm,font=\small]
\node[font=\bfseries] at (2.6,3.25) {Real: sphere with eight bigons};
\node[font=\bfseries] at (9.8,3.25) {Complex: truncated octahedron};
% Round-sphere embedding of the Real unary graph; angles are degrees.
% Eight equatorial vertices; the two edges in each sector bow north/south.
% The remaining northern and southern regions are the two R4 octagons.
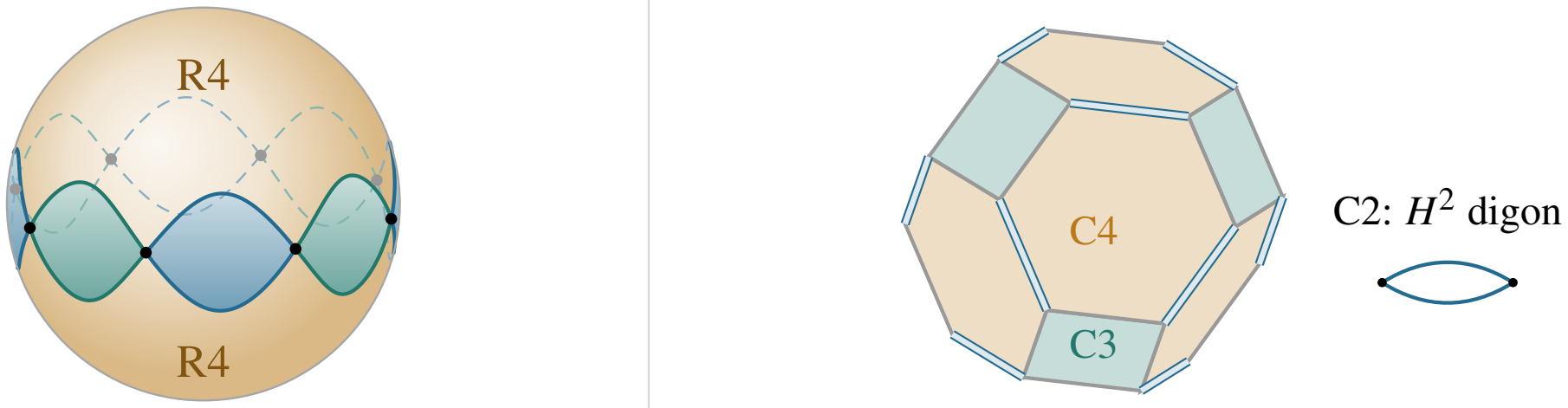
\pgfdeclareradialshading{RealAmberSphere}{\pgfpoint{-6bp}{8bp}}{color(0bp)=(eqAmber!6);color(12bp)=(eqAmber!20);color(25bp)=(eqAmber!52);color(50bp)=(eqAmber!52)}
\pgfmathdeclarefunction{RealLatitude}{2}{\pgfmathparse{18*sin(4*(#1-45*#2))}}
\pgfmathdeclarefunction{RealLowerVisible}{2}{\pgfmathparse{max(-RealLatitude(#1,#2),atan(-cos(#1-17)/tan(15)))}}
\pgfmathdeclarefunction{RealSphereX}{2}{\pgfmathparse{cos(#2)*sin(#1-17)}}
\pgfmathdeclarefunction{RealSphereY}{2}{\pgfmathparse{-sin(15)*cos(#2)*cos(#1-17)+cos(15)*sin(#2)}}
\newcommand{\GeoSphereLens}[4]{%
 \ifdim #3pt<#4pt
  \edef\LensColour{\csname colour#1\endcsname}
  \path[shade,top color=\LensColour!24,bottom color=\LensColour!65]
   plot[domain=#3:#4,samples=49,variable=\t]
    ({RealSphereX(\t,RealLatitude(\t,#2))},{RealSphereY(\t,RealLatitude(\t,#2))})
   --plot[domain=#4:#3,samples=49,variable=\t]
    ({RealSphereX(\t,RealLowerVisible(\t,#2))},{RealSphereY(\t,RealLowerVisible(\t,#2))})--cycle;
 \fi}
\newcommand{\GeoSphereArc}[6]{%
 \edef\LensColour{\csname colour#1\endcsname}
 \def\ArcSide{#6}\def\HiddenSide{back}
 \ifx\ArcSide\HiddenSide
   \draw[\LensColour!55,densely dashed,line width=.45pt]
 \else
   \draw[\LensColour,line width=.8pt]
 \fi
   plot[domain=#4:#5,samples=49,variable=\t]
    ({RealSphereX(\t,#3*RealLatitude(\t,#2))},{RealSphereY(\t,#3*RealLatitude(\t,#2))});}
\newcommand{\GeoSphereVertex}[2]{%
 \def\VertexSide{#2}\def\HiddenSide{back}
 \ifx\VertexSide\HiddenSide
  \fill[black!40]
 \else
  \fill[black]
 \fi ({RealSphereX(45*#1,0)},{RealSphereY(45*#1,0)}) circle(.85pt);}
\begin{scope}[shift={(2.6,1.35)},scale=1.5]
 \shade[shading=RealAmberSphere] (0,0) circle(1);
\GeoSphereLens{R3}{0}{0.00000000}{45.00000000}
\GeoSphereLens{R2}{1}{45.00000000}{90.00000000}
\GeoSphereLens{R3}{2}{90.00000000}{111.99123093}
\GeoSphereLens{R2}{3}{135.00000000}{135.00000000}
\GeoSphereLens{R3}{4}{180.00000000}{180.00000000}
\GeoSphereLens{R2}{5}{225.00000000}{225.00000000}
\GeoSphereLens{R3}{6}{283.09571559}{315.00000000}
\GeoSphereLens{R2}{7}{315.00000000}{360.00000000}
\GeoSphereArc{R3}{2}{-1}{103.09571559}{135.00000000}{back}
\GeoSphereArc{R3}{2}{1}{111.99123093}{135.00000000}{back}
\GeoSphereArc{R2}{3}{-1}{135.00000000}{180.00000000}{back}
\GeoSphereArc{R2}{3}{1}{135.00000000}{180.00000000}{back}
\GeoSphereArc{R3}{4}{-1}{180.00000000}{225.00000000}{back}
\GeoSphereArc{R3}{4}{1}{180.00000000}{225.00000000}{back}
\GeoSphereArc{R2}{5}{-1}{225.00000000}{270.00000000}{back}
\GeoSphereArc{R2}{5}{1}{225.00000000}{270.00000000}{back}
\GeoSphereArc{R3}{6}{-1}{270.00000000}{291.99123093}{back}
\GeoSphereArc{R3}{6}{1}{270.00000000}{283.09571559}{back}
\GeoSphereArc{R3}{0}{-1}{0.00000000}{45.00000000}{front}
\GeoSphereArc{R3}{0}{1}{0.00000000}{45.00000000}{front}
\GeoSphereArc{R2}{1}{-1}{45.00000000}{90.00000000}{front}
\GeoSphereArc{R2}{1}{1}{45.00000000}{90.00000000}{front}
\GeoSphereArc{R3}{2}{-1}{90.00000000}{103.09571559}{front}
\GeoSphereArc{R3}{2}{1}{90.00000000}{111.99123093}{front}
\GeoSphereArc{R3}{6}{-1}{291.99123093}{315.00000000}{front}
\GeoSphereArc{R3}{6}{1}{283.09571559}{315.00000000}{front}
\GeoSphereArc{R2}{7}{-1}{315.00000000}{360.00000000}{front}
\GeoSphereArc{R2}{7}{1}{315.00000000}{360.00000000}{front}
\GeoSphereVertex{0}{front}
\GeoSphereVertex{1}{front}
\GeoSphereVertex{2}{front}
\GeoSphereVertex{3}{back}
\GeoSphereVertex{4}{back}
\GeoSphereVertex{5}{back}
\GeoSphereVertex{6}{back}
\GeoSphereVertex{7}{front}
\draw[black!35,line width=.45pt] (0,0) circle(1);
\node[eqAmber!70!black,font=\small] at (0,.66) {R4};
\node[eqAmber!70!black,font=\small] at (0,-.80) {R4};
\end{scope}

\node[font=\footnotesize,align=center] at (2.6,-.65) {Two amber caps; dashed edges lie behind.};
\node at (2.6,-1.1) {$4$ digons $+\ 4$ digons $+\ 2$ octagons};
\draw[draw=gray!80,fill=eqAmber!25,thick] (9.9408,0.4371)--(9.7606,-0.0765)--(10.1211,0.1495)--(10.6619,0.8891)--(10.8422,1.4027)--(10.4817,1.1767)--cycle;
\draw[draw=gray!80,fill=eqGreen!25,thick] (10.4817,1.1767)--(10.8422,1.4027)--(10.4817,2.2450)--(10.1211,2.0191)--cycle;
\draw[draw=gray!80,fill=eqAmber!25,thick] (9.2197,2.1218)--(10.1211,2.0191)--(10.4817,2.2450)--(9.9408,2.5738)--(9.0394,2.6765)--(8.6789,2.4505)--cycle;
\draw[draw=gray!80,fill=eqGreen!25,thick] (8.8592,0.0262)--(9.7606,-0.0765)--(9.9408,0.4371)--(9.0394,0.5399)--cycle;
\draw[draw=gray!80,fill=eqGreen!25,thick] (8.1381,1.7109)--(8.6789,1.3822)--(9.2197,2.1218)--(8.6789,2.4505)--cycle;
\draw[draw=gray!80,fill=eqAmber!25,thick] (8.3183,0.3550)--(8.8592,0.0262)--(9.0394,0.5399)--(8.6789,1.3822)--(8.1381,1.7109)--(7.9578,1.1973)--cycle;
\draw[draw=gray!80,fill=eqAmber!25,thick] (9.0394,0.5399)--(9.9408,0.4371)--(10.4817,1.1767)--(10.1211,2.0191)--(9.2197,2.1218)--(8.6789,1.3822)--cycle;
\draw[eqBlue,double=eqBlue!15,double distance=1.2pt,line width=.4pt] (8.3183,0.3550)--(8.8592,0.0262);
\draw[eqBlue,double=eqBlue!15,double distance=1.2pt,line width=.4pt] (7.9578,1.1973)--(8.1381,1.7109);
\draw[eqBlue,double=eqBlue!15,double distance=1.2pt,line width=.4pt] (10.1211,0.1495)--(9.7606,-0.0765);
\draw[eqBlue,double=eqBlue!15,double distance=1.2pt,line width=.4pt] (9.0394,2.6765)--(8.6789,2.4505);
\draw[eqBlue,double=eqBlue!15,double distance=1.2pt,line width=.4pt] (9.0394,0.5399)--(8.6789,1.3822);
\draw[eqBlue,double=eqBlue!15,double distance=1.2pt,line width=.4pt] (10.6619,0.8891)--(10.8422,1.4027);
\draw[eqBlue,double=eqBlue!15,double distance=1.2pt,line width=.4pt] (9.9408,2.5738)--(10.4817,2.2450);
\draw[eqBlue,double=eqBlue!15,double distance=1.2pt,line width=.4pt] (9.9408,0.4371)--(10.4817,1.1767);
\draw[eqBlue,double=eqBlue!15,double distance=1.2pt,line width=.4pt] (9.2197,2.1218)--(10.1211,2.0191);
\node[font=\footnotesize] at (12.1,1.3) {C2: $H^2$ digon};
\draw[eqBlue,thick] (11.6,.75) to[bend left=32] (12.6,.75);
\draw[eqBlue,thick] (11.6,.75) to[bend right=32] (12.6,.75);
\fill (11.6,.75) circle (1pt); \fill (12.6,.75) circle (1pt);
\node[eqAmber,font=\footnotesize] at (9.4,1.15) {C4};
\node[eqGreen,font=\footnotesize] at (9.4,.28) {C3};
\node at (9.8,-1.1) {$12$ digons $+\ 6$ squares $+\ 8$ hexagons};
\draw[gray!30] (6,-3.25)--(6,3.45);

\node[align=left,anchor=north west,font=\footnotesize] at (.2,-1.55) {
  \GeoKey{R3}\quad $H^2=I$ (four digons)\\[3pt]
  \GeoKey{R2}\quad $Z^2=I$ (four digons)\\[3pt]
  \GeoKey{R4}\quad $(HZ)^4=-I$ (two octagons)};
\node[align=left,anchor=north west,font=\footnotesize] at (6.5,-1.55) {
  \GeoKey{C2}\quad $H^2=I$ (twelve digons)\\[3pt]
  \GeoKey{C3}\quad $S^4=I$ (six squares)\\[3pt]
  \GeoKey{C4}\quad $(HS)^3=\omega I$ (eight hexagons)};
\node[draw=black!25,rounded corners,fill=black!2,text width=12.2cm,
 align=left,anchor=north,font=\footnotesize,inner sep=7pt] at (6.4,-3.55) {
 \textrm{Lower bound:} even color totals on the sphere make the three
 face parities well defined; one equation contributes at most one color vector.\\[3pt]
 \textrm{Upper bound:} attach every face. The resulting sphere is simply
 connected, so the three equation types fill every loop.\\[3pt]
 \textrm{Exact phases:} use the relators $(-1)(HZ)^4$ and
 $\omega^{-1}(HS)^3$, not the uncorrected mixed words.};
\end{tikzpicture}

\caption{Unary Cayley graphs as colored spheres. The legends give
face counts and exact scalar corrections. Dashed edges lie behind the
real sphere; the inset enlarges a doubled $H$ edge in the complex graph.
Hidden faces are omitted.}
\FigureLink{fig:geometric-unary}
\label{fig:geometric-unary}
\end{RuleFigure}

For real circuits, use the Cayley graph of the one-qubit operators
modulo $C_2$, with edges labeled $H,Z$; for complex circuits, use the
operators modulo $C_8$ and labels $H,S$. Following an edge in reverse
reads the formal inverse of its label. A word traces a closed walk from
the identity vertex exactly when its operator is scalar. Identifying
walks that differ by immediate backtracking therefore gives the kernel
of evaluation with scalars ignored.

If such a word evaluates to $\lambda I$, multiplying it by the scalar
$\lambda^{-1}$ gives a word evaluating to $I$.
Lemma~\ref{lem:scalars} identifies this group of closed walks with $K_1$,
including its conjugation action. Conjugating a word moves its loop by
a left translation of the graph and adds a connecting path and its
reverse. In the graphs below, left translations preserve face colors.
Thus the records of Lemma~\ref{lem:colored-sphere} are preserved by
circuit contexts, as required by Lemma~\ref{lem:geometric-obstruction}.

For the real case, conjugation on the Pauli $X,Z$ plane gives
\[
 H:(X,Z)\mapsto(Z,X),\qquad Z:(X,Z)\mapsto(-X,Z).
\]
These generate the eight symmetries of a square. The projective Cayley
graph is an alternating octagon with each side doubled: the two positive
generator edges on a side are distinct, not an edge and its formal
inverse. On the sphere it has four $H^2$ digons, four $Z^2$ digons, and
two $(HZ)^4$ octagons. Left multiplication preserves these three face
types. Their even multiplicities give three independent records,
detected by $H^2=I$, $Z^2=I$, and $(HZ)^4=-I$.

\begin{samepage}
For the complex case, the Pauli actions are
\[
 H:(X,Y,Z)\mapsto(Z,-Y,X),\qquad S:(X,Y,Z)\mapsto(Y,-X,Z).
\]
These generate the 24 rotations of the cube. Apply them to $(1,0,2)$:
the orbit consists of the 24 permutations of $(0,\pm1,\pm2)$.
Joining nearest neighbors gives the truncated octahedron. At $(1,0,2)$
the three neighbors are its $H$, $S$, and $S^{-1}$ images, namely
$(2,0,1)$ and $(0,\pm1,2)$; rotations transport this check to every
vertex. Its six squares follow $S^4$, and its eight hexagons follow
$(HS)^3$. Double its twelve $H$ edges, each lying between hexagons,
to retain the two positive $H$ traversals. This inserts twelve $H^2$
digons and gives the required Cayley multigraph. The three color
multiplicities are therefore $12,6,8$, all even. The exact face
identities are $H^2=I$, $S^4=I$, and $(HS)^3=\omega I$; the last
is a conjugate of the displayed $C4$ relator.
\par\end{samepage}

Two one-qubit operators with the same action on all Pauli operators
differ only by a scalar. Indeed, an operator fixing $X$ and $Z$ by
conjugation is scalar. In the real case its scalar is $\pm1$.
In the complex case, determinants of $H,S$ lie in the fourth roots
of unity, so any generated scalar lies in the eighth roots;
$(HS)^3=\omega I$ supplies that scalar group. Thus the Pauli actions
identify exactly the stated projective groups.

Lemma~\ref{lem:geometric-obstruction} therefore forces three unary
equations in either theory.

\begin{samepage}
\begin{remark}[Unary completeness from the same spheres]\label{rem:unary-fillings}
Attaching all faces makes each unary graph a sphere, which is simply
connected. Every closed walk can therefore be contracted by moving it
across faces and cancelling immediate backtracking. Each face move
uses the corresponding unary equation in a circuit context, with the
exact scalar correction specified above.
Thus the three unary equations are both sufficient and necessary.
\end{remark}
\par\end{samepage}

\end{document}